\documentclass[twocolumn,trackchanges]{aastex701}

\usepackage{graphicx}	
\usepackage{amsmath}	
\usepackage{physics}
\usepackage{CJK}
\usepackage{mathtools}
\usepackage{xcolor}
\usepackage{bm}
\graphicspath{{./}{figures/}}
\usepackage[T1]{fontenc}

\begin{document}
\begin{CJK*}{UTF8}{gbsn}
\title{{\tt GRACE-DG} II: Extending Dust Collisional Dynamics with Momentum Transfer \& Its Implication on Streaming Instability}


\author[0009-0008-1149-4217]{Jing Yang (杨晶)}
\email[show]{jing-yan24@mails.tsinghua.edu.cn}
\affiliation{Chen-Ning Yang Institute for Advanced Study, Tsinghua University, Beijing 100084, P. R. China}

\author[0000-0003-3328-6300]{Ka Wai Ho}
\email[show]{kawaiho@kitp.ucsb.edu}
\affiliation{Kavli Institute for Theoretical Physics, University of California, Santa Barbara, CA 93106, USA}

\author[0000-0001-7420-9606]{Zhuo Chen (陈卓)}
\email{chenzhuo\_astro@mail.tsinghua.edu.cn}
\affiliation{Chen-Ning Yang Institute for Advanced Study, Tsinghua University, Beijing 100084, P. R. China}

\author[0000-0001-6906-9549]{Xue-Ning Bai (白雪宁)}
\email{xbai@mail.tsinghua.edu.cn}
\affiliation{Chen-Ning Yang Institute for Advanced Study, Tsinghua University, Beijing 100084, P. R. China}
\affiliation{Department of Astronomy, Tsinghua University, Beijing 100084, P. R. China}
\begin{abstract}
In protoplanetary disks, dust collisional growth and gas--dust hydrodynamics proceed on overlapping timescales, jointly shaping disk evolution and planet formation. Following this coupled evolution in hydrodynamic simulations has been limited by computational cost and by collision schemes that omit momentum transfer. Here, we extend the high-order discontinuous Galerkin solver \texttt{GRACE-DG} to conserve mass and momentum across sticking, cratering, mass transfer, and fragmentation. We also derive a new set of analytic velocity solutions for momentum-conserving coagulation and fragmentation, and verify the solver against them. Coupled to the GPU-accelerated multifluid code \texttt{Aether.jl}, the scheme is applied to two-dimensional stratified streaming instability simulations initialized with small, non-clumping grains. Once coagulation carries grains into the instability regime, we show that collisional momentum transfer is a key factor in filament confinement, secondary grain growth, and strong clumping. Even at moderate dust-to-gas ratios ($\varepsilon \sim 10$--$30$), it damps differential drift below the fragmentation threshold, advancing the onset of clumping and more than doubling peak dust densities relative to the coagulation run that conserves mass alone. We further find that collisional evolution and hydrodynamic transport jointly shape the local grain size distribution, leading to departures from a simple power law. At the modest cost of $\sim 100$ GPU hours per two-dimensional run, our approach opens a pathway toward a self-consistent, three-dimensional picture of planet-forming disks.
\end{abstract}



\section{Introduction}\label{sec:intro}


How sub-micron dust in protoplanetary disks grows into kilometer-scale planetesimals remains one of the central open questions in planet formation \citep{Johansen2014,Drazkowska2023}. Direct sticking collisions build millimeter- to centimeter-sized pebbles, but further growth stalls at the fragmentation and radial drift barriers once collision speeds exceed the fragmentation threshold or grains drift inward faster than they can grow \citep{Blum2008,Birnstiel2012,Birnstiel2024}. The streaming instability \citep[SI;][]{Youdin2005,Johansen2007} offers the leading pathway past these barriers by concentrating drifting solids into dense filaments that can collapse under self-gravity. Yet hydrodynamic SI simulations with fixed grain sizes show that strong clumping at canonical disk metallicities ($Z \sim 0.01$--$0.02$) generally requires marginally coupled pebbles with Stokes numbers $\tau_s \sim 0.1$, with thresholds that become more demanding under steeper radial pressure gradients or turbulence \citep{Bai2010a,Bai2010b,Li2021,Lim2026} and depend sensitively on the full grain-size distribution \citep{Krapp2019,Zhu2021,Matthijsse2025}. Dust growth has largely been modeled in one-dimensional disks with prescribed grain velocities \citep{Smoluchowski1916,Brauer2008,Birnstiel2010}, whereas the SI has been studied at static grain sizes. Treated separately, the small aggregates left by fragmentation and the pebbles required by the SI often do not match.

In a real disk, dust growth and gas--dust dynamics are tightly coupled and proceed on overlapping timescales. Grain sizes grow on a collisional timescale $\sim (Z\Omega)^{-1}$ \citep{Birnstiel2012}, where $\Omega$ is the Keplerian orbital frequency, or roughly 16 orbits for $Z = 0.01$. This is comparable to the tens to hundreds of orbits over which disk instabilities develop \citep{Lesur2023}. Following the two together is already revising our picture of protoplanetary disks. In the vertical shear instability, for instance, grain growth and settling remove the small dust needed for radiative cooling and gradually weaken the instability \citep{Fukuhara2021,Pfeil2026}. In planetesimal formation, the coupling works in the opposite direction. Stratified SI simulations with dust coagulation \citep{Ho2024} and subsequent studies \citep{Carrera2025,Tominaga2025,Vallucci-Goy2026,Pierens2026} have shown that collisional growth can carry initially small grains into the SI-active regime, while dense filaments damp differential drift through aerodynamic backreaction \citep{Nakagawa1986} and allow grains to grow further. The Stokes number is therefore not a fixed external parameter of the SI, but an evolving property of the coupled flow.

Exploring this coupled regime in multidimensional simulations has been difficult largely because of computational cost. Evaluating the nonlinear Smoluchowski collision integrals in every grid cell scales as $O(N^2)$ to $O(N^3)$ with the number of mass bins $N$, and conventional binned schemes require many bins per decade in mass to avoid artificially rapid growth \citep{Ohtsuki1990,Drazkowska2014}. Two-dimensional hydrodynamic models with full size spectra have therefore needed roughly 150 dust species \citep{Drazkowska2019}, and each of the stratified SI runs of \citet{Ho2024} required several $10^5$ CPU hours. In three dimensions, most studies have relied on one or two representative dust populations \citep{Vericel2021,Vorobyov2024} or omitted fragmentation \citep{Bate2022,Lombart2026}. Fortunately, two recent advances are changing this picture. High-order discontinuous Galerkin (DG) schemes \citep{Lombart2021,Lombart2024} capture the mass distribution accurately with only a few bins per decade, while GPU-accelerated codes now offer a much faster path for both coagulation \citep{Robinson2024} and multifluid dust--gas hydrodynamics \citep[\texttt{Aether.jl};][]{Ho2026}. In Paper~I \citep{Yang2026}, we introduced \texttt{GRACE-DG}, extending the DG approach from purely destructive fragmentation to general collision outcomes, including sticking, cratering, and mass transfer, with roughly two bins per decade in mass.

However, coupling a size-resolved coagulation solver to multifluid hydrodynamics leaves a basic physical piece unresolved: the transfer of momentum during dust collisions. In a multifluid simulation, each grain-size bin evolves its own velocity, and the velocity differences between bins enter the collision kernel directly, setting both collision rates and whether impacts stick or fragment. Yet the Smoluchowski equation evolves mass alone. When grains stick or shatter, momentum conservation requires the products to carry their parents' momentum rather than adopting the velocity already present in the destination bin. Omitting this exchange breaks total dust momentum conservation whenever different sizes move at different speeds. In a smooth, dust-poor disk, aerodynamic drag quickly relaxes every grain size toward its local drift velocity. In sharp, dust-rich structures such as SI filaments or disk traps, velocities can depart from local drag equilibrium and dust--dust collisions can compete with gas drag. In these regimes, collisional momentum exchange directly alters inter-species relative velocities, feeding back on both particle drift and fragmentation. While exchange terms have been written for two-population dust models \citep{Vorobyov2018,Pfeil2025}, a general conservative treatment across a resolved size distribution with realistic collision outcomes has not yet been incorporated into multifluid hydrodynamic simulations.

In this paper, we extend \texttt{GRACE-DG} to evolve dust mass and momentum together and integrate it into the GPU-accelerated multifluid MHD code \texttt{Aether.jl} \citep{Ho2026}. By formulating a momentum flux in grain-mass space that mirrors the mass equation of Paper~I, the solver treats sticking, cratering, mass transfer, and fragmentation within the same high-order DG update while strictly conserving total dust mass and momentum. Implemented as a local, operator-split module, this framework can be applied to a broad range of protoplanetary disk problems, from the vertical shear and magnetorotational instabilities to planet--disk interactions. Here we use it in stratified SI simulations to examine how the fragmentation threshold and collisional momentum transfer shape dust growth and clumping.

The remainder of this paper is organized as follows. In Section~\ref{sec:method}, we derive the conservative momentum equations, outline their DG discretization, and describe the coupling to \texttt{Aether.jl}. In Section~\ref{sec:tests}, we validate the solver against new analytic velocity solutions for three standard coagulation and fragmentation kernels. In Section~\ref{sec:SI}, we apply the coupled code to two-dimensional stratified SI simulations to isolate the roles of the fragmentation velocity and collisional momentum transfer. We discuss the broader implications and caveats in Section~\ref{sec:discussion} and summarize our conclusions in Section~\ref{sec:conclusion}.

\section{Method}\label{sec:method}

The evolution of solids in protoplanetary disks involves transport in both physical space and grain-mass space. While radial drift and vertical settling redistribute solids throughout the disk, coagulation and fragmentation continually redistribute mass among grains with different degrees of aerodynamic coupling to the gas. Following the momentum carried by solids as they grow and fragment allows us to connect these two aspects of dust evolution. To this end, we extend the formulation of Paper~I by treating each component of dust momentum as a passive scalar during mass redistribution. Coupled to multifluid hydrodynamics, this approach enables us to follow how collisional growth shapes the transport and concentration of solids and how the resulting dust dynamics feed back on their subsequent growth.

In this section, we derive the conservative equations governing collisional momentum transfer (Section~\ref{subsec:equations}) and present the high-order discontinuous Galerkin scheme used to evolve dust mass and momentum together (Section~\ref{subsec:numerical}). We then describe how we couple \texttt{GRACE-DG} to \texttt{Aether.jl} through operator splitting and evaluate the physical collision kernels from local gas and dust properties (Section~\ref{subsec:coupling}).

\subsection{Momentum equations}\label{subsec:equations}

The collisional evolution of the dust mass distribution can be described by a generalized Smoluchowski equation \citep{Smoluchowski1916}. We formulate the coagulation and fragmentation processes separately as follows:
\begin{equation}\label{eq:fcoag}
\begin{split}
     \frac{\partial f(x,\tau)}{\partial \tau}=&\frac{1}{2}\int_0^x\mathcal{K}_{\mathrm{coag}}(x-y,y)f(x-y,\tau)f(y,\tau)\,\mathrm{d}y\\
    &-f(x,\tau)\int_0^{\infty}\mathcal{K}_{\mathrm{coag}}(x,y)f(y,\tau)\,\mathrm{d}y,
\end{split}
\end{equation}

\begin{equation}\label{eq:ffrag}
\begin{split}
    \frac{\partial f(x,\tau)}{\partial \tau}=&\frac{1}{2}\int_x^{\infty}
    \mathrm{d}y\int_0^{y}\mathrm{d}z\,\mathcal{K}_{\mathrm{frag}}(y-z,z)b(x,y-z,z)\\
    &\times f(y-z,\tau)f(z,\tau) \\
    &-f(x,\tau)\int_0^{\infty}\mathcal K_{\mathrm{frag}}(x,y)f(y,\tau)\,\mathrm{d}y,
\end{split}
\end{equation}
where $f(x,\tau)$ is the grain number density per unit mass for grains of mass $x$ at time $\tau$, and $\mathcal{K}_{\mathrm{coag}}(x,y)$ and $\mathcal{K}_{\mathrm{frag}}(x,y)$ are the coagulation and fragmentation kernels, respectively, denoting the collision rate coefficient between two grains of masses $x$ and $y$. Thus, they have units of $[\mathrm{length}^3/\mathrm{time}]$. The breakage kernel $b(x,y,z)$ describes the distribution of fragments of mass $x$ produced from a collision between particles of masses $y$ and $z$. It is defined on $x\in(0,y+z]$ and satisfies the local mass conservation $\int_0^{y+z} x\, b(x,y,z)\,\mathrm{d}x = y+z$.

\begin{figure}[h]
    \centering
    \includegraphics[width=\columnwidth]{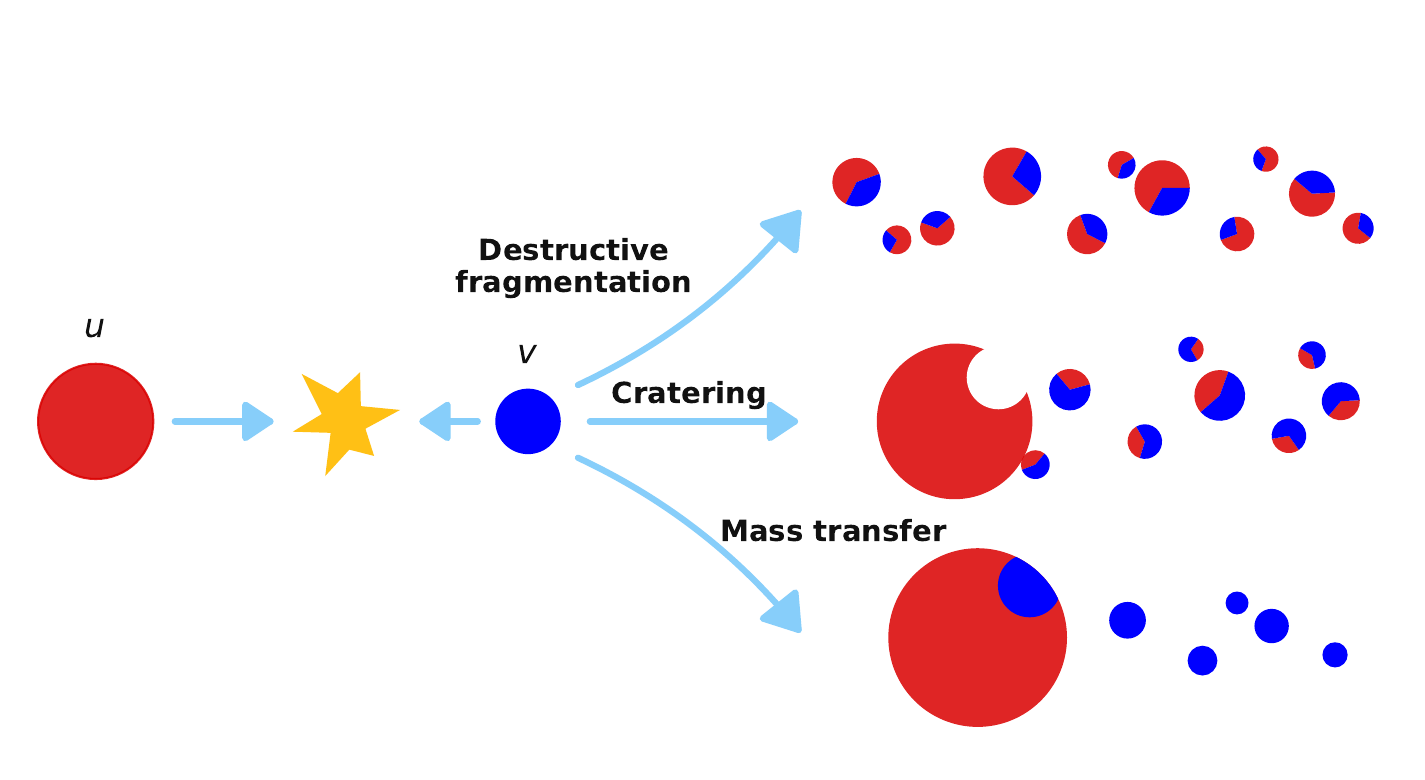}
    \caption{Schematic illustration of diverse physical collision outcomes, including destructive fragmentation, cratering, and mass transfer. These distinct interaction regimes dictate the specific mass partitioning function $a(x;u,v)$ and the breakage kernel $b(x,u,v)$ during dust collisions.}
    \label{fig:collision_outcomes}
\end{figure}

Alongside the mass transfer, dust collisions inherently involve the exchange of momentum. By treating the dust momentum as a passive scalar, we assume that the mass transferred during these collisions simply carries its original velocity. Furthermore, assuming direction-independent collision kernels allows us to treat each velocity component in the same way. We therefore focus on a single momentum density component $p(x,\tau) = v_d(x) x f(x,\tau)$, where $v_d(x)$ denotes the velocity of grains of mass $x$. To illustrate the momentum evolution, we take the fragmentation process as the general framework since coagulation is a mathematical special case with $b(x, u, v) = \delta(x-(u+v))$. Building upon Equation (\ref{eq:ffrag}), the evolution of the momentum density $p(x,\tau)$ is written directly as:
\begin{equation}\label{eq:pfrag}
\begin{split}
    \frac{\partial p(x,\tau)}{\partial \tau}=&\frac{1}{2}\int_x^{\infty}\mathrm{d}y\int_0^{y}\mathrm{d}z\,\mathcal{K}_{\mathrm{frag}}(y-z,z)b(x,y-z,z)\\
    &\times \big[a(x;y-z,z)v_d(y-z)+a(x;z,y-z)v_d(z)\big]\\
    &\times x f(y-z,\tau)f(z,\tau) \\
    &-p(x,\tau)\int_0^{\infty}\mathcal K_{\mathrm{frag}}(x,y)f(y,\tau)\,\mathrm{d}y,
\end{split}
\end{equation}
where $a(x;u,v)$ represents the mass fraction of a collision product of mass $x$ that originates from the parent particle $u$ in a collision between particles $u$ and $v$. It naturally satisfies $a(x;u,v)+a(x;v,u)=1$ and the local mass conservation $\int_0^{u+v} x a(x;u,v) b(x,u,v) \,\mathrm{d}x = u$.

As illustrated in Figure \ref{fig:collision_outcomes}, this mathematical formulation naturally accommodates a diverse range of physical collision outcomes, spanning from mass transfer and cratering to destructive fragmentation. The specific form of the mass partitioning function, $a(x;u,v)$, is dictated by the underlying collision physics. We assume that collisional fragments are initially drawn from the smaller projectile grain. The total mass that ends up as fragments depends on the mass ratio of the colliding grains \citep[for the exact prescription of $m_{\mathrm{frag}}$, see Equation 48 in Paper I][]{Yang2026}. If this fragment mass exceeds the projectile's mass, the additional required material is subsequently excavated from the larger target grain.

To integrate the evolution of the momentum distribution into our previous numerical framework, it is highly advantageous to recast the governing equations into a conservative form. By defining the mass density as $g(x,\tau) = xf(x,\tau)$ and the corresponding momentum density as $p(x,\tau) = v_d(x)g(x,\tau)$, the temporal evolution of the system can be expressed as a set of coupled scalar conservation laws:
\begin{equation}\label{eq:mass_cons}
\frac{\partial g(x,\tau)}{\partial\tau}+\frac{\partial}{\partial x}\big(F_{\mathrm{coag}}[g]+F_{\mathrm{frag}}[g]\big)=0,
\end{equation}
\begin{equation}\label{eq:mom_cons}
\frac{\partial p(x,\tau)}{\partial\tau}+\frac{\partial}{\partial x}\big(G_{\mathrm{coag}}[g,p]+G_{\mathrm{frag}}[g,p]\big)=0.
\end{equation}
In this formulation, $F_{\mathrm{coag}}$ and $F_{\mathrm{frag}}$ represent the mass fluxes across the mass coordinate $x$ driven by coagulation and fragmentation, respectively. The conservative mass fluxes are explicitly given by \citep{Tanaka1996,Yang2026}:
\begin{equation}\label{eq:F_coag}
\begin{split}
    F_{\mathrm{coag}}[g](x,\tau)=\int_0^x \mathrm{d}u\int_{x-u}^{\infty}\mathrm{d}v
     \mathcal{K}_{\mathrm{coag}}(u,v)g(u,\tau)\frac{g(v,\tau)}{v},
\end{split}
\end{equation}
\begin{equation}\label{eq:F_frag}
\begin{split}
    F_{\mathrm{frag}}[g](x,\tau)=&\int_0^x \mathrm{d}u\int_{x-u}^{\infty}\mathrm{d}v\int_x^{u+v}\mathrm{d}w\,\frac{w}{v(u+v)}\\
    &\times\mathcal{K}_{\mathrm{frag}}(u,v)b(w,u,v)g(u,\tau)g(v,\tau)\\
    &-\int_x^{\infty} \mathrm{d}u\int_0^{\infty}\mathrm{d}v\int_0^x \mathrm{d}w\,\frac{w}{v(u+v)}\\
    &\times\mathcal{K}_{\mathrm{frag}}(u,v)b(w,u,v)g(u,\tau)g(v,\tau).
\end{split}
\end{equation}

We derive the analogous momentum fluxes $G_{\mathrm{coag}}$ and $G_{\mathrm{frag}}$. The resulting terms structurally mirror the mass fluxes, manifesting mathematically as a direct substitution of the mass-weighting factor $u/(u+v)$ with the partition function $a(w;u,v)$:
\begin{equation}\label{eq:G_coag}
\begin{split}
    G_{\mathrm{coag}}[g,p](x,\tau)=\int_0^x \mathrm{d}u\int_{x-u}^{\infty}\mathrm{d}v\mathcal{K}_{\mathrm{coag}}(u,v)p(u,\tau)\frac{g(v,\tau)}{v},
\end{split}
\end{equation}
\begin{equation}\label{eq:G_frag}
\begin{split}
    G_{\mathrm{frag}}[g,p](x,\tau)=&\int_0^x \mathrm{d}u\int_{x-u}^{\infty}\mathrm{d}v\int_x^{u+v}\mathrm{d}w\,\frac{w}{uv}a(w;u,v)\\
    &\times\mathcal{K}_{\mathrm{frag}}(u,v)b(w,u,v)p(u,\tau)g(v,\tau)\\
    &-\int_x^{\infty} \mathrm{d}u\int_0^{\infty}\mathrm{d}v\int_0^x \mathrm{d}w\,\frac{w}{uv}a(w;u,v)\\
    &\times\mathcal{K}_{\mathrm{frag}}(u,v)b(w,u,v)p(u,\tau)g(v,\tau).
\end{split}
\end{equation}
Both the mass and momentum fluxes are intrinsically non-local quantities. Specifically, evaluating the mass flux $F$ at a given mass coordinate $x$ requires the global distribution of the dust mass density $g$. Similarly, the momentum flux $G$ depends on the global distributions of both mass $g$ and momentum $p$. This inherent non-locality arises because the collisional evolution at any specific mass scale is dynamically coupled to the entire particle population.

\subsection{Numerical scheme}\label{subsec:numerical}

To solve the coupled conservative equations for the mass and momentum densities, we employ a discontinuous Galerkin (DG) scheme \citep{cockburn_rungekutta_2001,Liu2019,Lombart2021,Lombart2022,Lombart2024}. While the complete mathematical formalism and implementation details of the \texttt{GRACE-DG} framework are comprehensively documented in paper I, we outline the primary numerical workflow here. The procedure begins by discretizing the computational domain $[x_{\mathrm{min}}, x_{\mathrm{max}}]$ into $N$ subintervals. Each mass bin is defined as $I_j = [x_{j-1/2}, x_{j+1/2}]$ for $j \in [0, N-1]$. The $j$-th cell has a width of $h_j = x_{j+1/2} - x_{j-1/2}$ and is centered at $x_j = (x_{j+1/2} + x_{j-1/2})/2$.

Within each cell $I_j$, the continuous mass and momentum distributions are approximated by a linear combination of Legendre polynomials up to degree $k$. Specifically, the local mass density $g(x,\tau)$ and momentum density $p(x,\tau)$ are expanded as:
\begin{equation}\label{eq:dg_approx_g}
    \forall x\in I_j \quad g(x,\tau)\approx g_j(x,\tau) = \sum_{i=0}^k g_j^i(\tau)\phi_i(\xi_j(x)),
\end{equation}
\begin{equation}\label{eq:dg_approx_p}
    \forall x\in I_j \quad p(x,\tau)\approx p_j(x,\tau) = \sum_{i=0}^k p_j^i(\tau)\phi_i(\xi_j(x)),
\end{equation}
where $g_j^i(\tau)$ and $p_j^i(\tau)$ denote the time-dependent coefficients for the $i$-th Legendre basis function $\phi_i$ within $I_j$, and $\xi_j(x) = \frac{2}{h_j}(x-x_j)$ is used to map $x\in I_j$ onto $\xi_j \in [-1,1]$.

It is straightforward to show that the zeroth-order coefficients, $g_j^0(\tau)$ and $p_j^0(\tau)$, correspond exactly to the cell-averaged densities. Advancing these averages in time requires evaluating the fluxes only at the cell interfaces, whereas updating the higher-order coefficients involves integrating the non-local fluxes across the cell interior \citep[see Equations 15 and 16 of][for the exact update equations]{Yang2026}. Following the Gaussian quadrature implementation detailed in Paper I, the momentum flux $G$ is accumulated simultaneously within the same computational triple loop used for the mass flux $F$, incurring minimal overhead.

The Courant--Friedrichs--Lewy (CFL) time step constraint is chosen to strictly guarantee the positivity of the updated cell-averaged mass density, $(g_j^0)^{n+1} > 0$:
\begin{equation}\label{eq:dt}
    \Delta t < \frac{h_j \cdot (g_j^0)^n}{|F[g](x_{j-1/2}) - F[g](x_{j+1/2})|}.
\end{equation}
For time integration, we employ a third-order strong stability preserving Runge-Kutta (SSPRK) scheme \citep{Gottlieb2001} in our numerical benchmark tests to ensure high temporal accuracy. 
Following each time step, a slope limiter is applied to the higher-order coefficients ($k \ge 1$) to enforce the strict positivity of the reconstructed mass distribution $g$. Although the momentum density $p$ is a signed quantity and naturally exempt from positivity constraints, it is advanced using the exact same time step $\Delta t$ and subjected to the identical slope limiter to maintain numerical consistency and stability across the coupled framework.

\subsection{Hydrodynamic coupling}\label{subsec:coupling}

We couple the collisional and fluid dynamics by treating coagulation and fragmentation as local mass and momentum source terms for each dust fluid. The system is integrated using a standard operator splitting scheme: we first advance the macroscopic fluid dynamics via \texttt{Aether.jl}, and then explicitly integrate the collisional source terms using \texttt{GRACE-DG}. This coagulation update is applied at a fixed time interval of $\Delta t_{\rm coag} = 0.1\, \Omega^{-1}$, where $\Omega$ is the local Keplerian frequency.

Before invoking the collisional module, we map the macroscopic fluid properties tracked by \texttt{Aether.jl} onto the zeroth-order DG coefficients. For a given dust fluid associated with mass bin $I_j$ of width $h_j$, the hydrodynamic solver provides the spatial mass density $\rho_j$ and bulk velocity $v_j$. Assuming all dust grains within this bin share the identical bulk velocity, the zeroth-order mass and momentum coefficients are initialized as:
\begin{align}
    g_j^0 &= \frac{\rho_j}{h_j}, \\
    p_j^0 &= v_j g_j^0 = \frac{\rho_j v_j}{h_j}.
\end{align}
Within any spatial cell, the total dust mass ($\sum_j g_j^0 h_j$) and momentum ($\sum_j p_j^0 h_j$) remain strictly conserved during the coagulation update. Once \texttt{GRACE-DG} completes this step, the evolved zeroth-order coefficients are mapped back into macroscopic spatial densities and bulk velocities, which are then passed to \texttt{Aether.jl} to resume the hydrodynamic integration.

While our numerical benchmarks employ highly idealized collision kernels, practical hydrodynamic simulations require physically motivated relative velocity prescriptions. Following \citet{Stammler2022}, the squared effective relative velocity between grains of masses $x$ and $y$ is evaluated as the quadrature sum of turbulent, Brownian, and bulk kinematic contributions:
\begin{equation}\label{eq:dv_rms}
    \Delta v_{\mathrm{rms}}^2(x,y) = \Delta v_{\mathrm{turb}}^2 + \Delta v_{\mathrm{BM}}^2 + \Delta v_{\mathrm{bulk}}^2.
\end{equation}
Following the closed-form analytical expressions of \citet{Ormel2007}, the turbulent velocity contribution $\Delta v_{\mathrm{turb}}$ depends on the local hydrodynamic environment, particularly the turbulence parameter, $\alpha$. Thermal gas fluctuations impart random motions to the dust particles. This Brownian motion component, which dominates the relative velocities of small grains, is evaluated using the local sound speed $c_s$,
\begin{equation}
    \Delta v_{\mathrm{BM}}^2(x,y) = \frac{8 \mu m_p c_s^2 (x+y)}{\pi x y}.
\end{equation}
Finally, the bulk relative velocity squared $\Delta v_{\mathrm{bulk}}^2$ is computed directly from the difference between the macroscopic velocity vectors of the interacting dust fluids. This locally resolved kinematic difference naturally replaces the parameterized analytic radial drift and vertical settling velocities typically assumed in one-dimensional models.

Assuming the relative velocities between interacting grains follow a Maxwellian distribution characterized by a size-dependent root-mean-square (rms) velocity $\Delta v_{\mathrm{rms}}(x,y)$, the physical collision kernels for coagulation and fragmentation take the general form:
\begin{equation}\label{eq:kernel_phys}
    \mathcal{K}_{\mathrm{coag/frag}}(x,y) = \sigma(x,y)\Delta v_{\mathrm{rms}}(x,y) \beta_{\mathrm{coag/frag}}(x,y).
\end{equation}
Here $\sigma(x,y) = \pi\,[a(x) + a(y)]^2$ represents the geometric cross section for spherical grains, where $a(x) = [3x / (4\pi\rho_s)]^{1/3}$ is the grain radius and $\rho_s$ is the internal grain material density, and the dimensionless coefficient $\beta_{\rm coag/frag}(x,y)$ defines the probability of the corresponding collision outcome. By coupling this conservative \texttt{GRACE-DG} module with the \texttt{Aether.jl} hydrodynamics framework, we self-consistently capture the two-way feedback between macroscopic fluid kinematics and microscopic grain size evolution. This integrated model establishes a robust foundation for the streaming instability simulations detailed in Section \ref{sec:SI}.

\section{Benchmark tests}\label{sec:tests}

In this section, we validate the extended scheme against three benchmarks with known analytic solutions for both mass and momentum: constant-kernel coagulation (Section~\ref{subsec:coag_constant}), additive-kernel coagulation (Section~\ref{subsec:coag_additive}), and multiplicative-kernel fragmentation (Section~\ref{subsec:frag_multi}). Across all tests, we adopt an initial exponential mass distribution $f(x,0) = \exp(-x)$ and discretize the mass domain into $N = 40$ logarithmically spaced bins using a Legendre polynomial basis of degree $k = 2$. For each benchmark, we consider two initial velocity profiles: a primary linear profile, $v_d(x,0) = x$, and a demanding stress test, $v_d(x,0) = 1/x$, in which every grain initially carries unit momentum.

\subsection{Pure coagulation test with the constant kernel}\label{subsec:coag_constant}

\begin{figure*}[t]
    \centering
    \includegraphics[width=\textwidth]{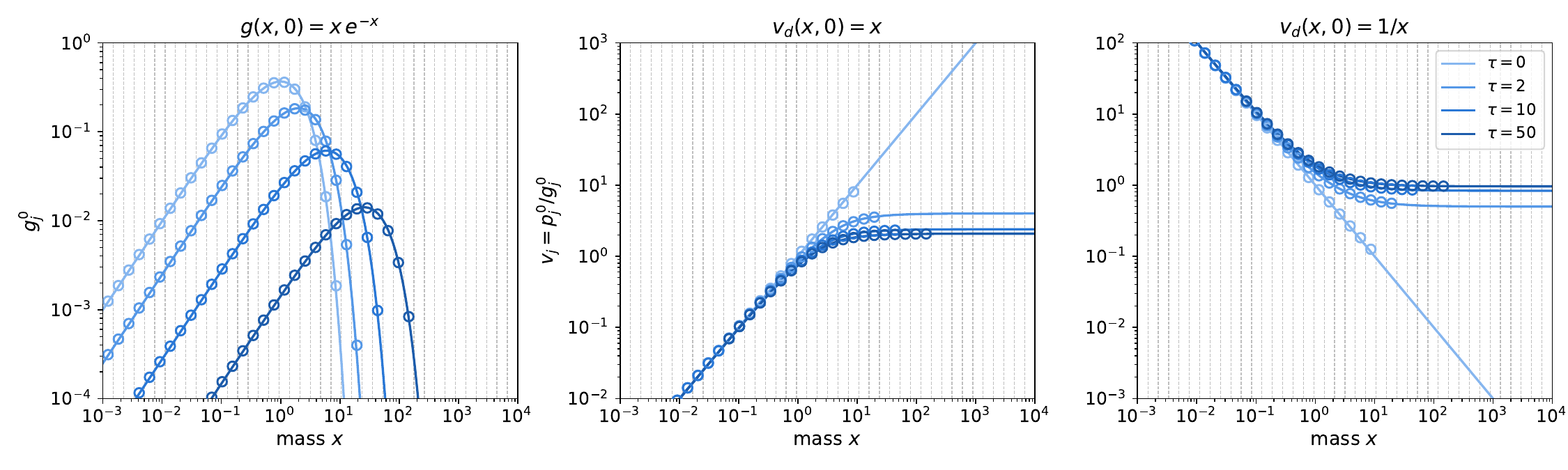}
    \caption{Time evolution of the pure coagulation benchmark with the constant kernel at $\tau = 0, 2, 10,$ and $50$. The left panel shows the mass density evolution starting from $g(x,0) = x e^{-x}$. The middle and right panels show the dust velocity evolution for the primary case ($v_d(x,0) = x$) and the stress test ($v_d(x,0) = 1/x$), respectively. Solid lines denote the exact analytic solutions, circles denote the numerical bin-averaged velocities $v_j = p_j^0/g_j^0$, and vertical gray lines mark the mass-bin boundaries. Bins with $g_j^0 < 10^{-4}$ are omitted from the velocity panels (see Section~\ref{subsec:error_analysis}).}
    \label{fig:coag_constant}
\end{figure*}

For pure coagulation with a constant kernel $\mathcal{K}_{\mathrm{coag}}(x,y) = 1$ and $f(x,0) = \exp(-x)$, the analytic solution to Equation~\ref{eq:fcoag} is $f(x,\tau) = \frac{4}{T^2} \exp\left(-\frac{2x}{T}\right)$, where $T \equiv 2 + \tau$ \citep{Scott1968}. To obtain the exact momentum evolution, we apply a Laplace transform directly to the governing momentum equation, yielding closed-form solutions for both the momentum density and the dust velocity (complete derivations for all three benchmarks are provided in Appendix~\ref{sec:velocity_solution}). We evolve this test on the mass domain $x \in [10^{-3}, 10^4]$.
For the primary initial velocity $v_d(x,0) = x$, the initial momentum density is $p(x,0) = x^2 \exp(-x)$. The analytic momentum density evolves as
\begin{equation}\label{eq:p_cc_x}
    p(x,\tau) = \frac{8}{\tau^2}\left(e^{-x} - e^{-2x/T}\right) + \frac{8x}{\tau T}e^{-2x/T},
\end{equation}
yielding the corresponding dust velocity
\begin{equation}\label{eq:v_cc_x}
    v_d(x,\tau) = \frac{2(2+\tau)}{\tau} \left[ 1 - \frac{1-e^{-\zeta}}{\zeta} \right], \quad \text{where } \zeta = \frac{\tau x}{2+\tau}.
\end{equation}
For the stress test $v_d(x,0) = 1/x$, the initial momentum density is $p(x,0) = \exp(-x)$, and the analytic momentum density is
\begin{equation}\label{eq:p_cc_ox}
    p(x,\tau) = \frac{4}{T^2}e^{-2x/T}(1+\lambda x), \quad \text{where } \lambda = \frac{\tau}{T},
\end{equation}
which gives the dust velocity
\begin{equation}\label{eq:v_cc_ox}
    v_d(x,\tau) = \frac{1}{x} + \frac{\tau}{2+\tau}.
\end{equation}
Figure~\ref{fig:coag_constant} shows the evolution of the mass density and dust velocities at $\tau = 0, 2, 10,$ and $50$. Across the entire mass domain, the numerical bin-averaged velocities closely track the analytic solutions. In particular, the scheme performs robustly at both ends of the mass spectrum: as grains grow, it accurately captures the large-mass velocity profiles flattening onto uniform plateaus that asymptotically approach $2(2+\tau)/\tau \to 2$ (primary test) and $\tau/(2+\tau) \to 1$ (stress test) as $\tau \to \infty$; at the small-mass boundary, it remains stable and cleanly resolves the divergent $1/x$ velocity profile in the stress test.

\subsection{Pure coagulation test with the additive kernel}\label{subsec:coag_additive}

\begin{figure*}[t]
    \centering
    \includegraphics[width=\textwidth]{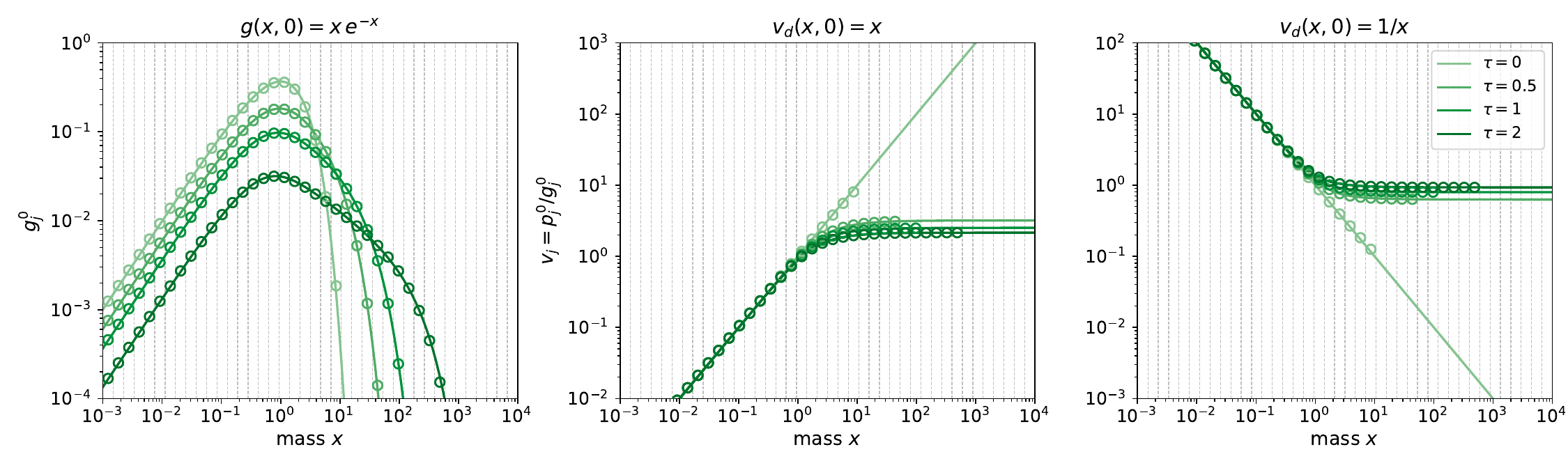}
    \caption{Same as Figure~\ref{fig:coag_constant}, but for the pure coagulation benchmark with the additive kernel evaluated at $\tau = 0, 0.5, 1,$ and $2$.}
    \label{fig:coag_additive}
\end{figure*}

For pure coagulation with an additive kernel $\mathcal{K}_{\mathrm{coag}}(x,y) = x + y$ and $f(x,0) = \exp(-x)$, the analytic solution is $f(x,\tau) = \frac{1-T}{x\sqrt{T}} e^{-(1+T)x} I_1(2x\sqrt{T})$, where $T \equiv 1 - e^{-\tau}$ and $I_1$ is the modified Bessel function of the first kind \citep{Scott1968}. As in the constant-kernel benchmark, the computational domain spans $x \in [10^{-3}, 10^4]$.
For the primary case $v_d(x,0) = x$, the analytic momentum density is
\begin{equation}\label{eq:p_ca_x}
    p(x,\tau) = \frac{2(1-T)}{T}e^{-(1+T)x}\left[I_0(2x\sqrt{T}) - \frac{I_1(2x\sqrt{T})}{x\sqrt{T}}\right],
\end{equation}
and the corresponding dust velocity is
\begin{equation}
    v_d(x,\tau) = \frac{2}{\sqrt{T}} \left[ \frac{I_0(2x\sqrt{T})}{I_1(2x\sqrt{T})} - \frac{1}{x\sqrt{T}} \right].
\end{equation}
For the stress test $v_d(x,0) = 1/x$, the analytic momentum density is
\begin{equation}\label{eq:p_ca_ox}
    p(x,\tau) = (1-T)e^{-(1+T)x}I_0(2x\sqrt{T}),
\end{equation}
which yields the dust velocity
\begin{equation}
    v_d(x,\tau) = \sqrt{T} \frac{I_0(2x\sqrt{T})}{I_1(2x\sqrt{T})}.
\end{equation}
Figure~\ref{fig:coag_additive} presents the evolution of the mass density and dust velocities at $\tau = 0, 0.5, 1,$ and $2$. Because the collision rate scales linearly with the interacting masses, the additive kernel drives markedly faster grain growth than the constant kernel, rapidly shifting the bulk of the dust mass into larger bins. Despite this rapid evolution, the solver again resolves the $1/x$ divergence at the small-mass boundary and accurately captures the large-mass velocity plateaus converging toward their asymptotic limits as $\tau \to \infty$: $2/\sqrt{T} \to 2$ for the primary test and $\sqrt{T} \to 1$ for the stress test.

\subsection{Pure fragmentation test with the multiplicative kernel}\label{subsec:frag_multi}

\begin{figure*}[t]
    \centering
    \includegraphics[width=\textwidth]{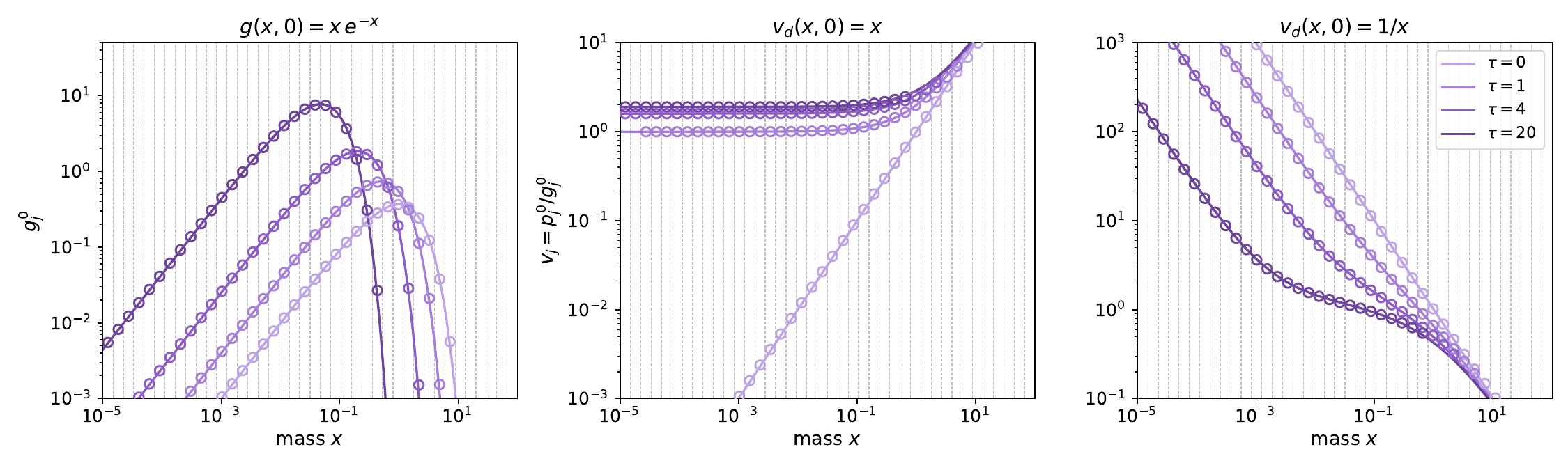}
    \caption{Same as Figure~\ref{fig:coag_constant}, but for the pure fragmentation benchmark with the multiplicative kernel evaluated at $\tau = 0, 1, 4,$ and $20$.}
    \label{fig:frag_multi}
\end{figure*}

For pure fragmentation, we adopt a symmetric breakage kernel $b(x,y,z) = \tilde{b}(x,y;z) + \tilde{b}(x,z;y)$ with a uniform binary fragment mass distribution,
\begin{equation}\label{eq:binary_breakage}
    \tilde{b}(x,y;z) = \begin{cases}
    2/y, & 0 < x \le y, \\
    0, & x > y,
    \end{cases}
\end{equation}
which yields an expected fragment multiplicity of $\int_0^y \tilde{b}(x,y;z)\,\mathrm{d}x = 2$ and strictly satisfies local mass conservation, $\int_0^y x\tilde{b}(x,y;z)\,\mathrm{d}x = y$. With the multiplicative collision kernel $\mathcal{K}_{\mathrm{frag}}(x,y) = xy$ and $f(x,0) = \exp(-x)$, the exact analytic solution to Equation~\ref{eq:ffrag} is $f(x,\tau) = (1+\tau)^2\exp[-x(1+\tau)]$ \citep{Ziff1985}. To accommodate the fragmentation cascade toward smaller grain masses, we shift the computational domain to $x \in [10^{-5}, 10^2]$.
For the primary case $v_d(x,0) = x$, the exact momentum density evolves as
\begin{equation}
    p(x,\tau) = x(1+\tau)e^{-x(1+\tau)}\left[x(1+\tau)+2\tau\right],
\end{equation}
giving the dust velocity
\begin{equation}\label{eq:vx}
    v_d(x,\tau) = x + \frac{2\tau}{1+\tau}.
\end{equation}
For the stress test $v_d(x,0) = 1/x$, the analytic momentum density is
\begin{equation}
    p(x,\tau) = e^{-x(1+\tau)}\left[1 + \tau^2 x + x(2\tau - \tau^2 x)R(x)\right],
\end{equation}
where $R(x) \equiv e^x E_1(x)$ and $E_1(x) = \int_x^{\infty} (e^{-t}/t)\,\mathrm{d}t$ is the exponential integral. The corresponding dust velocity is
\begin{equation}\label{eq:vox}
    v_d(x,\tau) = \frac{1}{(1+\tau)^2}\left[\frac{1}{x} + 2\tau R(x) + \tau^2\left(1 - xR(x)\right)\right].
\end{equation}
Figure~\ref{fig:frag_multi} illustrates the evolution at $\tau = 0, 1, 4,$ and $20$. Unlike coagulation, fragmentation drives a destructive cascade that continuously transfers mass from larger to smaller bins, governing the small-mass kinematics: in the primary case, fragmenting massive grains inject high-momentum debris into the small-mass end, raising the velocity onto a uniform plateau of $2\tau/(1+\tau)$; in the stress test, the initial $1/x$ small-mass divergence persists but is uniformly damped by a factor of $(1+\tau)^{-2}$. Meanwhile, the massive grains in the large-$x$ tail remain largely unaffected by the cascade and retain their initial velocity profiles in both cases.

\subsection{Numerical accuracy and error analysis}\label{subsec:error_analysis}
As our collisional solver couples to the hydrodynamic equations through bin-averaged fluid quantities, accurately tracking the mean mass and momentum in each bin is essential. We therefore quantify the numerical accuracy across all three benchmarks using the mass-weighted relative errors of the dust velocity and mass density against their bin-averaged analytic counterparts:
\begin{align}
    e_{v_d} &= \frac{\sum_j h_j g_j^0 \left| v_j - \langle v_d \rangle_j^{\mathrm{analytic}} \right|}{\sum_j h_j g_j^0 \left| \langle v_d \rangle_j^{\mathrm{analytic}} \right|}, \label{eq:err_vd} \\
    e_{g} &= \frac{\sum_j h_j g_j^0 \left| g_j^0 - \langle g \rangle_j^{\mathrm{analytic}} \right|}{\sum_j h_j g_j^0 \left| \langle g \rangle_j^{\mathrm{analytic}} \right|}. \label{eq:err_g}
\end{align}
Here, $h_j$ is the width of the $j$-th logarithmically spaced mass bin, $v_j = p_j^0/g_j^0$ and $g_j^0$ are the numerical bin-averaged dust velocity and mass density, and $\langle v_d \rangle_j^{\mathrm{analytic}}$ and $\langle g \rangle_j^{\mathrm{analytic}}$ are the corresponding exact analytic solutions averaged over bin $j$. Table~\ref{tab:velocity_error} summarizes these errors evaluated at the final dimensionless time $\tau$ for each benchmark.

\begin{table*}[t!]
\centering
\caption{Mass-weighted relative errors in dust mass density ($e_g$, Equation~\ref{eq:err_g}) and dust velocity ($e_{v_d}$, Equation~\ref{eq:err_vd}), evaluated at the final dimensionless time $\tau$ for all three collisional benchmarks.}
\label{tab:velocity_error}
{\small\setlength{\tabcolsep}{6pt}
\begin{tabular*}{\textwidth}{@{\extracolsep{\fill}} l c c c c @{}}
\toprule
Benchmark Test & Final Time ($\tau$) & $e_{g}$ & $e_{v_d}$ [$v_d(x,0)=x$] & $e_{v_d}$ [$v_d(x,0)=1/x$] \\
\hline
Constant coagulation         & $50$ & $1.40\times 10^{-4}$ & $1.15\times 10^{-5}$ & $9.99\times 10^{-4}$ \\
Additive coagulation         & $2$  & $7.24\times 10^{-3}$ & $3.16\times 10^{-4}$ & $9.33\times 10^{-4}$ \\
Multiplicative fragmentation & $20$ & $6.04\times 10^{-6}$ & $7.45\times 10^{-7}$ & $1.62\times 10^{-6}$ \\
\hline
\end{tabular*}}
\vspace{2pt}
\parbox{\textwidth}{\footnotesize
\textbf{Notes.} All three benchmarks use $N = 40$ logarithmic mass bins and a Legendre polynomial basis of degree $k = 2$. Velocity errors $e_{v_d}$ are reported for both initial velocity profiles, $v_d(x,0) = x$ and $v_d(x,0) = 1/x$. In all three benchmarks, the mass distribution evolves independently of the velocity field, so both initial velocity profiles yield the same mass density error $e_g$.
}
\end{table*}

While the scheme achieves high global accuracy (with $e_{v_d} < 10^{-3}$ in all cases), the derived dust velocity loses precision in heavily depleted mass bins. This localized degradation is expected for a polynomial basis, which represents smooth distributions accurately but struggles to capture the steep exponential cutoff at the high-mass tail. Consequently, small relative inaccuracies in $g_j^0$ and $p_j^0$ within these tail bins are amplified in the ratio $v_j = p_j^0/g_j^0$. For visual clarity, we therefore omit velocity points from Figures~\ref{fig:coag_constant}--\ref{fig:frag_multi} in bins where $g_j^0 < 10^{-4}$. Importantly, this tail-bin behavior does not affect the macroscopic hydrodynamics because these bins carry negligible mass. The small mass-weighted errors in Table~\ref{tab:velocity_error} confirm that the net momentum exchange remains highly accurate.

\section{SI simulations with \texttt{Aether.jl}}\label{sec:SI}

\subsection{Numerical setups}\label{subsec:setup}
We utilize the GPU-accelerated \texttt{Aether.jl} code \citep{Ho2026} to conduct two-dimensional, axisymmetric simulations of the streaming instability within the $x$--$z$ plane of a local box. The disk is non-self-gravitating and unmagnetized, and the gas is modeled as an isothermal fluid characterized by a sound speed $c_s$ and a scale height $H \equiv c_s/\Omega$, where $\Omega$ is the local Keplerian orbital frequency. We parameterize the global radial pressure gradient as $\Pi \equiv \eta v_{K}/c_s = 0.05$, where $\eta v_K$ dictates the sub-Keplerian headwind. Dust is represented as one or more pressureless fluids that exchange momentum with the gas via mutual aerodynamic drag. In \texttt{Aether.jl}, the isothermal gas is evolved using piecewise linear method (PLM) spatial reconstruction with an HLLE Riemann solver, while the pressureless dust fluids are advanced using a Rusanov solver. The mutual drag coupling is integrated via a second-order implicit--explicit scheme (IMEX2P), ensuring that the hydrodynamic time step remains strictly bounded by the Courant--Friedrichs--Lewy (CFL) condition rather than the stiff relaxation times of small, tightly coupled grains. We adopt natural code units, normalizing lengths by $H$, time by $\Omega^{-1}$, and densities by the unperturbed midplane gas density $\rho_{g,0}$. 

Collision rates depend on the physical sizes of the grains, so we convert from code units to cgs units only within the coagulation module, adopting the disk parameters of the minimum-mass solar nebula (MMSN) at $R = 10\,{\rm au}$. Specifically, we set the gas surface density to $\Sigma_g = 53.8\,{\rm g\,cm^{-2}}$, the isothermal sound speed to $c_s = 5.6\times10^{4}\,{\rm cm\,s^{-1}}$, and the Keplerian orbital frequency to $\Omega = 6.3\times10^{-9}\,{\rm s^{-1}}$. The computational domain spans $L_x \times L_z = 0.8H \times 0.2H$ and is discretized over $N_x \times N_z = 1024 \times 256$ cells, yielding a uniform resolution of $1280$ cells per scale height. The full suite of six simulation runs and their physical and numerical parameters is summarized in Table \ref{tab:si_setup}.

\begin{table*}[ht!]
\centering
\caption{Parameters of the streaming-instability simulations: run-specific configurations for our six-run suite and fiducial physical and numerical parameters shared across the runs.}
\label{tab:si_setup}
{\small\setlength{\tabcolsep}{4pt}\begin{tabular*}{\textwidth}{@{\extracolsep{\fill}} l c c c l c c @{}}
\toprule
Run Name & Coagulation & $v_f\ [{\rm cm\,s^{-1}}]$ & Momentum Transfer & Bin Domain ($\tau_s$)\textsuperscript{a} & $t_{\rm end}\ [\Omega^{-1}]$ & Strong clumping \\
\hline
R1 (\texttt{no-coag-001}) & OFF & ---   & ---                    & $\tau_{s,0} = 0.01$       & $1000$ & No  \\
R2 (\texttt{no-coag-01})  & OFF & ---   & ---                    & $\tau_{s,0} = 0.1$        & $1000$ & Yes \\
R3 (\texttt{vf100})       & ON  & $100$ & ON                     & $10^{-4}$--$10$           & $1000$ & No  \\
R4 (\texttt{vf150})       & ON  & $150$ & ON                     & $10^{-4}$--$10$           & $1000$ & No  \\
R5 (\texttt{vf200})       & ON  & $200$ & ON                     & $10^{-4}$--$10$           & $1000$ & Yes \\
R6 (\texttt{vf200-nT})    & ON  & $200$ & OFF\textsuperscript{b} & $10^{-4}$--$10$           & $1000$ & Yes \\
\hline
\end{tabular*}}
\vspace{2pt}
\parbox{\textwidth}{\footnotesize
\textbf{Notes.} Common fiducial parameters shared across all six runs: box dimensions $L_x \times L_z = 0.8H \times 0.2H$, grid resolution $N_x \times N_z = 1024 \times 256$ ($1280$ cells per $H$), radial pressure gradient $\Pi = 0.05$, column dust-to-gas ratio $Z = 0.02$, and initial dust scale height $H_{d,0} = 0.025H$. Coagulation solver parameters (runs R3--R6): seed Stokes number $\tau_{s,0} = 0.01$, $N = 31$ log-uniform mass bins, DG polynomial degree $k = 2$, operator-splitting interval $\Delta t_{\rm coag} = 0.1\,\Omega^{-1}$, turbulent level of $\alpha = 10^{-5}$, and particle internal density $\rho_{s} = 1.68\ {\rm g\,cm^{-3}}$.\\
\textsuperscript{a}Runs R1 and R2 adopt a single-size dust approximation with fixed Stokes numbers of $\tau_{s,0} = 0.01$ and $0.1$, respectively, whereas Runs R3, R4, R5 and R6 initialize all dust mass at $\tau_{s,0} = 0.01$ (matching R1) and evolve a size distribution over $\tau_s \in [10^{-4}, 10]$, corresponding to $[a_{\min}, a_{\max}] = [12.8\,\mu\mathrm{m}, 128\,\mathrm{cm}]$.\\
\textsuperscript{b}In R6 (\texttt{vf200-nT}), collision product keeps its pre-collision velocity, corresponding to the classic mass-only coagulation treatment.
}
\end{table*}

We perform six primary runs designed to isolate the roles of grain growth, the fragmentation barrier, and collisional momentum transfer. Two monodisperse baseline runs without coagulation, R1 (\texttt{no-coag-001}) and R2 (\texttt{no-coag-01}), model the dust as a single fluid with fixed dimensionless stopping times of $\tau_{s,0} = 0.01$ and $\tau_{s,0} = 0.1$, respectively. The four coagulation runs, R3 (\texttt{vf100}), R4 (\texttt{vf150}), R5 (\texttt{vf200}), and R6 (\texttt{vf200-nT}), expand this to $N = 31$ distinct dust fluids, logarithmically spaced in mass across a Stokes number range of $\tau_{s} \in [10^{-4}, 10]$. In the corresponding Epstein drag regime, this range translates to aerodynamic radii from $12.8\,\mu{\rm m}$ up to $128\,{\rm cm}$. To ensure identical starting conditions with the small-grain baseline R1, the coagulation runs initialize the dust mass entirely within the single size bin of $\tau_{s,0} = 0.01$. In every run, the gas and dust begin in vertical hydrostatic equilibrium with an initial dust scale height of $H_{d,0} = 0.025H$ and a column dust-to-gas ratio of $Z = 0.02$. The instability is seeded by superimposing a $1\%$ white-noise perturbation onto the initial dust density field. The boundaries are periodic in both directions, an appropriate choice given that the sedimenting dust layer remains confined well within the vertical bounds of the domain.

Throughout this study, we neglect dust self-gravity and therefore use the Roche density as an approximate criterion for gravitational collapse. Using our adopted MMSN parameters, the Roche density evaluates to $\rho_{\rm Roche} \equiv 9\Omega^2/(4\pi G) \approx 177\,\rho_{g,0}$.

In the coagulation runs, the evolving size distribution is governed by the cell-local Smoluchowski equation and integrated via our \texttt{GRACE-DG} solver, which is operator-split from the macroscopic hydrodynamics and called every $\Delta t_{\rm coag} = 0.1\,\Omega^{-1}$. Within each logarithmic mass bin, the continuous distribution is reconstructed using a Legendre polynomial basis of order $k = 2$. We adopt an internal grain density of $\rho_{s} = 1.68\ {\rm g\,cm^{-3}}$, and a background turbulent intensity of $\alpha = 10^{-5}$. To test how the fragmentation barrier regulates SI clumping, we choose fragmentation velocities of $v_f = 100,\ 150,\ {\rm and}\ 200\ {\rm cm\,s^{-1}}$, with all runs self-consistently accounting for collisional momentum transfer when mass is exchanged between bins. Finally, to isolate the dynamical role of momentum redistribution during collisions, run R6 (\texttt{vf200-nT}) is identical to R5 ($v_f = 200\ {\rm cm\,s^{-1}}$) except that collisional momentum transfer is turned off.

\subsection{Results}\label{subsec:results}

At fixed column metallicity ($Z = 0.02$), radial pressure gradient ($\Pi = 0.05$), and turbulence strength ($\alpha = 10^{-5}$), strong clumping via the SI depends critically on whether dust coagulation can efficiently drive grain growth into the SI-active regime, which is ultimately regulated by the fragmentation velocity $v_f$. Furthermore, once strong clumping is triggered in runs R5 and R6, we observe a self-reinforcing feedback loop: coagulation promotes grain growth and enhances dust concentration, while the elevated local dust-to-gas ratio $\varepsilon \equiv \rho_d/\rho_g$ suppresses the bulk differential drift velocity $\Delta v_{\rm bulk}$ via aerodynamic backreaction and shortens the collision timescale, thereby alleviating fragmentation and driving secondary grain growth. Below, we examine the six runs in Table~\ref{tab:si_setup} by comparing the 2D dust-to-gas density morphology in the $x$--$z$ plane (Figure~\ref{fig:morphology}) alongside the time evolution of the peak dust density $\max(\rho_d/\rho_{g,0})$ and the mass-weighted mean Stokes number $\langle\tau_s\rangle$ (Figure~\ref{fig:time_evol}). To elucidate the underlying microphysical mechanisms, Figure~\ref{fig:distribution} further presents the evolved grain size distributions and the scaling of inter-species bulk relative velocities with the local dust-to-gas ratio $\varepsilon$.

\subsubsection{The effect of fragmentation velocity}

\begin{figure*}[ht!]
\centering
\includegraphics[width=\textwidth]{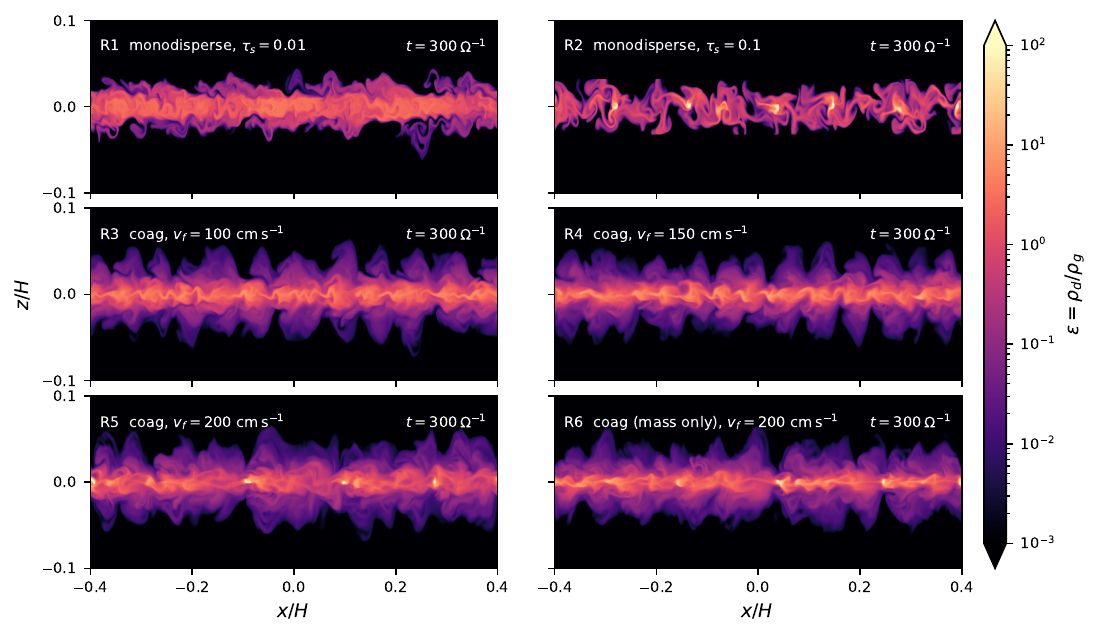}
\caption{2D snapshots of the local dust-to-gas density ratio $\varepsilon = \rho_d/\rho_g$ in the $x$--$z$ plane across all six runs in Table~\ref{tab:si_setup} at $t=300\, \Omega^{-1}$. Top row: monodisperse control runs without coagulation at $\tau_{s,0} = 0.01$ (R1, left) and $\tau_{s,0} = 0.1$ (R2, right). Middle row: coagulation runs with sub-critical fragmentation thresholds of $v_f = 100\ {\rm cm\,s^{-1}}$ (R3, left) and $v_f = 150\ {\rm cm\,s^{-1}}$ (R4, right), which exhibit only weak concentration. Bottom row: coagulation runs at $v_f = 200\ {\rm cm\,s^{-1}}$ with full collisional momentum transfer (R5, left) and without momentum transfer (R6, right), both exhibiting strong clumping, exceeding the Roche density.}
\label{fig:morphology}
\end{figure*}

\begin{figure}[ht!]
\centering
\includegraphics[width=\columnwidth]{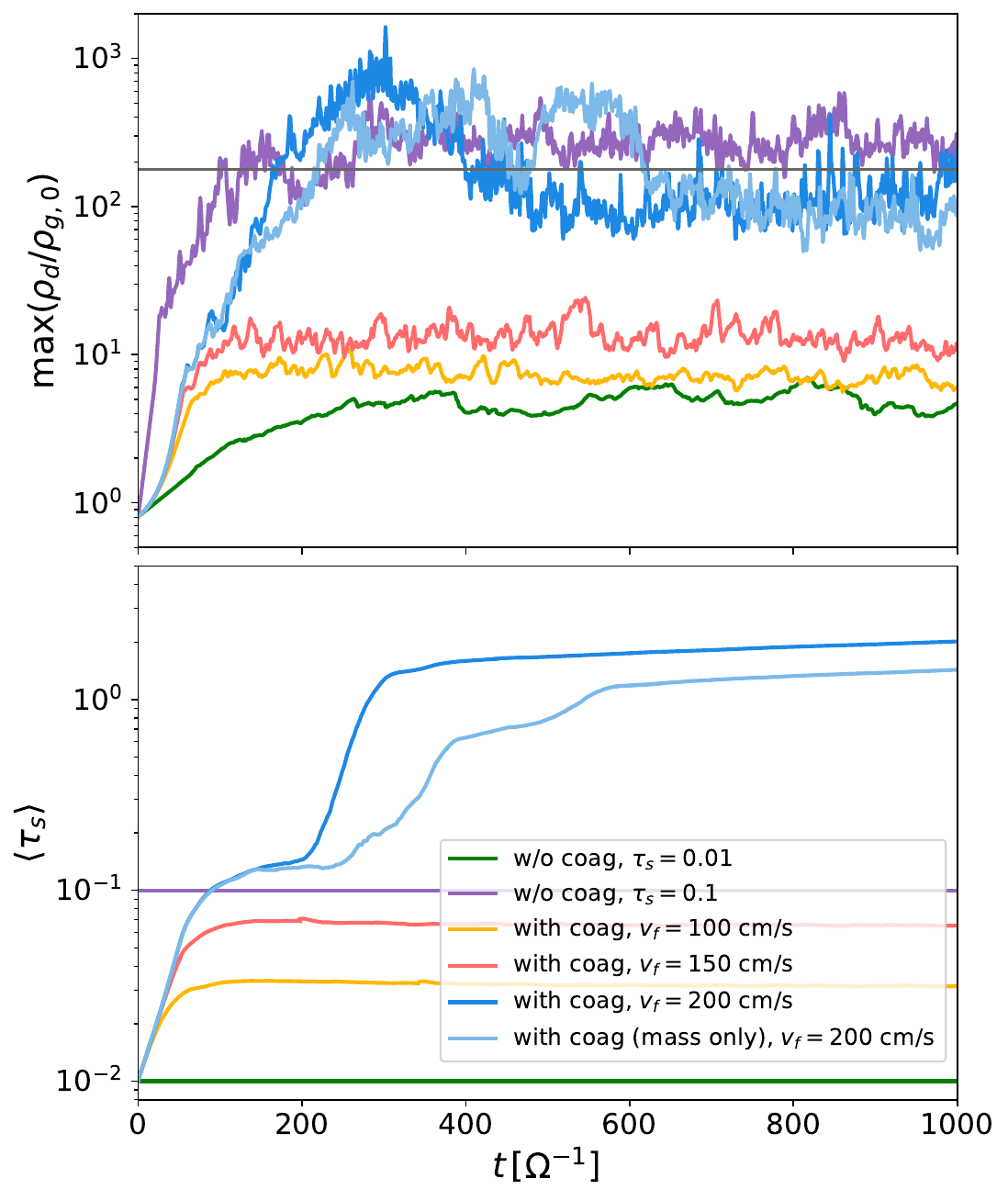}
\caption{Time evolution of the maximum normalized dust density $\max(\rho_d/\rho_{g,0})$ (top panel) and the domain-wide mass-weighted mean Stokes number $\langle\tau_s\rangle$ (bottom panel) for all six simulations. In the top panel, the horizontal gray solid line marks the Roche density threshold ($\rho_{\rm Roche} = 177\,\rho_{g,0}$). In the bottom panel, the horizontal green and purple lines indicate the fixed Stokes numbers of the monodisperse baselines R1 ($\tau_{s,0} = 0.01$) and R2 ($\tau_{s,0} = 0.1$), respectively.}
\label{fig:time_evol}
\end{figure}

We first establish the monodisperse baselines in runs R1 (\texttt{no-coag-001}) and R2 (\texttt{no-coag-01}), where dust coagulation is disabled and all solids evolve at fixed Stokes numbers of $\tau_{s,0} = 0.01$ and $0.1$, respectively. Following initial vertical sedimentation and the growth of linear SI modes, the tightly coupled run R1 saturates into a weakly perturbed steady state with a diffuse midplane layer (Figure~\ref{fig:morphology}, top-left panel). As shown in Figure~\ref{fig:time_evol}, its peak dust density plateaus at $\max(\rho_d/\rho_{g,0}) \approx 5$, remaining nearly two orders of magnitude below the Roche density $\rho_{\rm Roche} = 177\,\rho_{g,0}$ throughout the simulation. In stark contrast, the marginally coupled control run R2 crosses $\rho_{\rm Roche}$ at $t \approx 99\,\Omega^{-1}$, rapidly forming dense filaments (Figure~\ref{fig:morphology}, top-right panel) and sustaining strong clumping with a median $\max(\rho_d/\rho_{g,0}) \approx 270$. This dichotomy demonstrates that at $Z = 0.02$ and $\Pi = 0.05$, triggering strong SI clumping requires grains to reach $\tau_s \sim 0.1$, whereas solids at $\tau_s = 0.01$ remain below the clumping threshold, consistent with recent 3D stratified SI simulations \citep{Lim2026}.

\begin{figure}[ht!]
\centering
\includegraphics[width=\columnwidth]{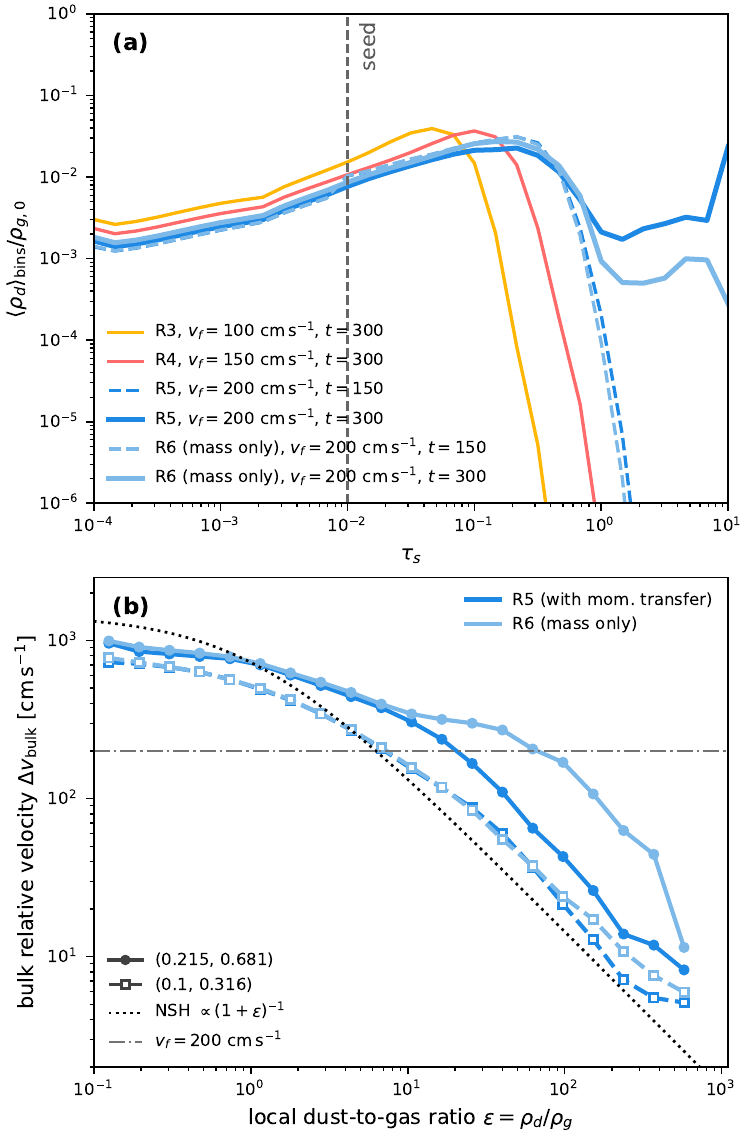}
\caption{Panel (a): Domain-averaged dust mass distribution across the $31$ logarithmic Stokes number bins $\langle\rho_d\rangle_{\rm bins}/\rho_{g,0}$, shown at $t = 300\,\Omega^{-1}$ for R3--R6 (solid curves) and at $t = 150\,\Omega^{-1}$ prior to strong clumping for R5 and R6 (dashed curves). The vertical dashed line marks the initial seed Stokes number ($\tau_{s,0} = 0.01$). Panel (b): Collision-rate-weighted ($\rho_{d,i}\rho_{d,j}$-weighted) bulk relative velocity $\Delta v_{\rm bulk}$ as a function of the local dust-to-gas ratio $\varepsilon = \rho_d/\rho_g$, compiled over all snapshots ($t = 10$--$1000\,\Omega^{-1}$) for R5 (deep blue) and R6 (light blue). Solid curves with filled circles represent a barrier-crossing pair $(0.215, 0.681)$, and dashed curves with open squares represent a main-reservoir pair $(0.1, 0.316)$. The black dotted curve shows the analytical NSH drift scaling $\propto (1 + \varepsilon)^{-1}$, and the horizontal dash-dotted line marks the fragmentation threshold $v_f = 200\ {\rm cm\,s^{-1}}$.}
\label{fig:distribution}
\end{figure}

When dust coagulation is enabled, runs R3--R6 all begin from the non-clumping seed size $\tau_{s,0} = 0.01$ and follow an identical exponential growth phase up to $t \approx 50\,\Omega^{-1}$, as shown in Figure~\ref{fig:time_evol}, before bifurcating sharply according to the fragmentation threshold $v_f$. In the sub-critical runs with $v_f \le 150\ {\rm cm\,s^{-1}}$, the fragmentation barrier limits maximum particle sizes, stalling the mean Stokes number at steady-state plateaus of $\langle\tau_s\rangle \approx 0.033$ in R3 (\texttt{vf100}) and $0.068$ in R4 (\texttt{vf150}). The grain size distributions in Figure~\ref{fig:distribution}a confirm that collisional fragmentation truncates the upper mass cutoff. Since the majority of the solid mass stays below the SI-active size range, the midplane dust layer exhibits only mild concentration in Figure~\ref{fig:morphology}, with peak densities reaching $\max(\rho_d/\rho_{g,0}) \approx 11$ in R3 and $24$ in R4, well below $\rho_{\rm Roche}$.

In contrast, raising the fragmentation threshold to $v_f = 200\ {\rm cm\,s^{-1}}$ in run R5 (\texttt{vf200}) allows the mean Stokes number to cross $\langle\tau_s\rangle = 0.1$ at $t \approx 90\,\Omega^{-1}$ before settling into a quasi-plateau at $\langle\tau_s\rangle \approx 0.14$ between $t \approx 100$ and $200\,\Omega^{-1}$. Prior to strong clumping ($t \lesssim 160\,\Omega^{-1}$), the bulk of the dust layer remains at moderate dust-to-gas ratios, where strong radial differential drift imposes a drift-induced fragmentation barrier as shown in Figure~\ref{fig:distribution}a. Nevertheless, this newly grown $\tau_s \sim 0.1$--$0.3$ population is already sufficient to drive vigorous SI concentration, pushing $\max(\rho_d/\rho_{g,0})$ past $\rho_{\rm Roche}$ at $t = 164\,\Omega^{-1}$. Once localized filaments exceed $\rho_{\rm Roche}$, rapid coagulation ignites within their dense cores and lifts the domain-averaged $\langle\tau_s\rangle$ off its plateau into a second growth phase.

Inside these dense filaments, heavy dust loading accelerates the gas toward the Keplerian speed via aerodynamic backreaction and weakens the local headwind. As shown by the dotted curve in Figure~\ref{fig:distribution}b, this damps $\Delta v_{\rm bulk}$ along the Nakagawa--Sekiya--Hayashi (NSH) equilibrium scaling $\propto (1 + \varepsilon)^{-1}$ \citep{Nakagawa1986}, reducing it to $\lesssim 10$--$40\ {\rm cm\,s^{-1}}$ for $\varepsilon \gtrsim 100$. Dropping $\Delta v_{\rm bulk}$ well below $v_f$ suppresses drift-driven fragmentation and initiates rapid sticking growth toward $\tau_s \sim 1$. As grains approach $\tau_s \sim 0.5$--$1$, however, the turbulent relative velocity $\Delta v_{\rm turb}$ increases to $\approx 200$--$250\ {\rm cm\,s^{-1}}$, reaching and slightly exceeding $v_f$. While comparable-mass collisions at these speeds result in destructive fragmentation, collisions between the newly formed $\tau_s \gtrsim 1$ grains and the abundant smaller $\tau_s \sim 0.1$--$0.3$ grains involve large mass ratios and shift into the mass-transfer regime illustrated in Figure~\ref{fig:collision_outcomes}. Rather than being shattered, these large grains gain net mass by sweeping up smaller particles, building up the $\tau_s > 1$ population at $t = 300\,\Omega^{-1}$ shown in Figure~\ref{fig:distribution}a.

\subsubsection{The effect of collisional momentum transfer}

To isolate the dynamical impact of momentum redistribution during grain collisions, we compare run R5 (\texttt{vf200}) with run R6 (\texttt{vf200-nT}). Whereas R5 self-consistently conserves total momentum by assigning collision products the mass-weighted velocities of their progenitors, R6 follows the classical mass-only prescription in which each mass bin retains its pre-collision velocity. During the initial coagulation phase ($t \lesssim 130\,\Omega^{-1}$), the macroscopic and microphysical evolution of the two runs is virtually identical. As shown in Figure~\ref{fig:time_evol}, grain growth increases the mean Stokes number from $\tau_{s,0} = 0.01$ to $\langle\tau_s\rangle \approx 0.1$ in both simulations before stalling at the fragmentation barrier imposed by $v_f = 200\ {\rm cm\,s^{-1}}$. By $t = 150\,\Omega^{-1}$, their grain size distributions remain nearly indistinguishable, both peaking at $\tau_s \approx 0.215$ (Figure~\ref{fig:distribution}a, dashed curves).

Once the dust population grows into the SI-active regime, however, the two runs diverge markedly at the onset of strong clumping. Run R5 undergoes significantly earlier and stronger clumping: its maximum dust density, $\max(\rho_d/\rho_{g,0})$, crosses the Roche threshold at $t = 164\,\Omega^{-1}$ and ultimately reaches $\approx 1600$ near $t = 300\,\Omega^{-1}$. In contrast, R6 crosses this threshold roughly $50\,\Omega^{-1}$ later and attains a substantially lower peak of $\approx 700$. Correspondingly, secondary grain growth in R6 begins later and proceeds more slowly, as illustrated by the evolution of $\langle\tau_s\rangle$. This structural contrast is evident in Figure~\ref{fig:morphology}, where R5 exhibits denser, more tightly confined filaments than R6.

The physical origin of this divergence reflects the interplay of spatial advection, gas--dust aerodynamic drag, and inter-species collisional momentum transfer. Classical NSH equilibrium accounts solely for gas--dust drag under spatial homogeneity, whereas the mass-only run R6 retains spatial advection while omitting collisional momentum transfer. As shown by the dashed curves with open squares in Figure~\ref{fig:distribution}b, the smaller-mass pair from the main reservoir at $\tau_s = 0.1 \times 0.316$ exhibits nearly identical $\Delta v_{\rm bulk}$ profiles in R5 and R6 up to $\varepsilon \sim 100$. For these well-coupled grains, the aerodynamic stopping distance is much shorter than the radial width of the SI filaments, so spatial advection is negligible and gas drag rapidly relaxes both species to the NSH drift. A modest difference emerges only at $\varepsilon \gtrsim 100$, where R6 declines more slowly than R5. This behavior can be understood by comparing the aerodynamic stopping time with the dust--dust collision timescale, $t_{\rm stop}/t_{\rm coll} \sim \varepsilon\,\Delta v/c_s$. For $\Delta v/c_s$ of order a few times $10^{-3}$, collisional drag becomes comparable to gas drag only at $\varepsilon \gtrsim 100$, further damping $\Delta v_{\rm bulk}$ in R5.

In contrast, the solid curves with filled circles in Figure~\ref{fig:distribution}b reveal that for the larger-mass pair approaching the fragmentation barrier at $\tau_s = 0.215 \times 0.681$, a pronounced discrepancy between R5 and R6 already develops at moderate dust-to-gas ratios of $\varepsilon \sim 10$--$30$. For the $\tau_s = 0.681$ grains, the combination of faster drift and a longer stopping time yields a stopping distance greater than the radial width of the filaments. Grains advected from upstream can therefore penetrate the filaments before gas drag restores local NSH equilibrium. Meanwhile, on the steep upper tail of the size distribution, large grains inside high-$\varepsilon$ filaments are predominantly formed in situ through collisions among slow-drifting grains around $\tau_s \sim 0.1$--$0.3$. Without collisional momentum transfer in R6, these newly formed grains adopt the high drift velocity advected from outside the filament, sustaining a plateau of $\Delta v_{\rm bulk} \approx 280$--$350\ {\rm cm\,s^{-1}} > v_f$ across $\varepsilon \sim 10$--$45$ until gas drag in denser clump cores at $\varepsilon \gtrsim 70$ decelerates them. As a result, large grains in R6 tend to drift out of the narrow filaments or fragment in high-speed collisions. Conversely, momentum conservation during collisions in R5 keeps newly grown grains at much lower, mass-weighted velocities, reducing $\Delta v_{\rm bulk}$ below $v_f$ by $\varepsilon \approx 20$ and keeping it $3$--$6\times$ lower than in R6 across $\varepsilon \sim 50$--$400$. Overall, collisional momentum transfer already plays a critical role in regulating dust evolution at moderate dust-to-gas ratios of $\varepsilon \sim 10$--$30$, prior to strong clumping.


\subsection{Performance Analysis}\label{subsec:performance}

We measured the cost of the coagulation update on two GPUs of different classes using the same numerical setup as in our SI simulations with coagulation (R3--R6 in Table~\ref{tab:si_setup}), with $N = 31$ mass bins, a DG polynomial degree of $k = 2$, and $1024 \times 256$ spatial cells. One is a consumer-grade NVIDIA RTX~5070~Ti desktop card and the other a data-center NVIDIA A100 with 40~GB of memory. A coagulation step advances the mass and momentum distributions in every cell through a full third-order SSPRK update. A hydrodynamic step advances the gas and all 31 dust fluids through the IMEX integrator of \texttt{Aether.jl}. One coagulation step takes as long as about 460 hydrodynamic steps on the RTX~5070~Ti and about 366 on the A100. The coagulation update is thus by far the most expensive operation in the calculation on either device, as anticipated from the single-cell timings of Paper~I.

One might be concerned that a ratio of several hundred makes such calculations impractical. However, the size distribution changes modestly over a hydrodynamic time step, and the coagulation update does not have to be applied at that rate. Earlier coupled calculations called the coagulation solver only every 50 hydrodynamic steps \citep[e.g.,][]{Drazkowska2019,Li2020} or every $0.1\,\Omega^{-1}$ \citep{Ho2024}. In our runs, the time step limit of Equation~(\ref{eq:dt}) is longer than $\Delta t_{\rm coag}$ in $99.98\%$ of the cells, so these cells cross the whole interval in a single step, and only the densest cells need a second. The solver can therefore be called once every few tens to few hundreds of hydrodynamic steps. At our resolution $\Delta t_{\rm coag}$ spans a few hundred steps, and the coagulation update then costs about as much as the hydrodynamics. We shall emphasize that a complete coagulation run to $t = 1000\,\Omega^{-1}$ takes about 120 GPU hours on a single RTX~5070~Ti, a significant reduction comparing to $\sim 10^5$ CPU hours for CPU runs \citep{Ho2024}.

\begin{figure*}[t]
\centering
\includegraphics[width=\textwidth]{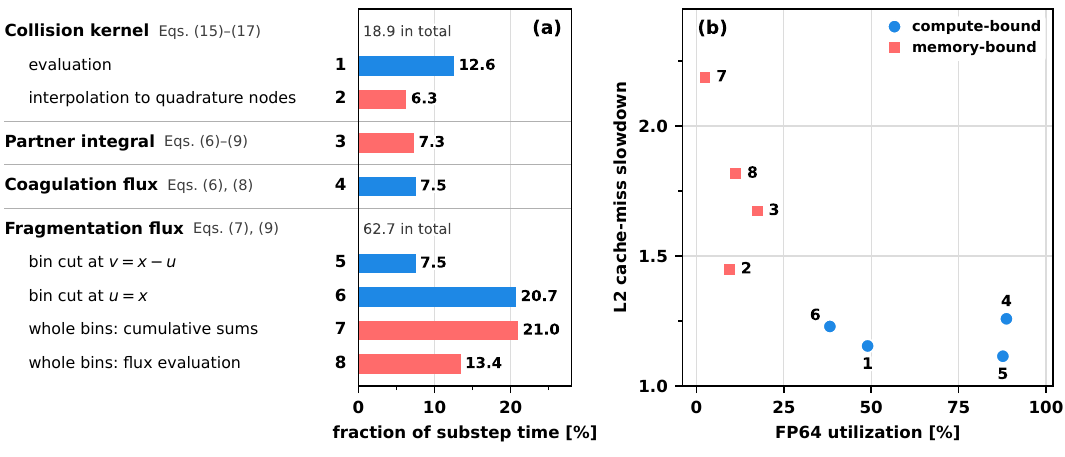}
\caption{Cost profile of the coagulation update on an NVIDIA A100. Panel (a): Share of the wall-clock time of a coagulation step spent in each of eight stages. Panel (b): Slowdown of each stage when its per-cell tables exceed the L2 cache, against its FP64 utilization, the fraction of the peak FP64 throughput of the A100 that the stage sustains. The numbers identify the stages listed in panel (a). Blue marks the compute-bound stages and red the memory-bound stages.}
\label{fig:cost}
\end{figure*}

Since the coagulation update accounts for a large share of the run time, we profiled it to see where the time goes. We did this on the A100, the more widely used device in computational astrophysics. Figure~\ref{fig:cost}a divides the wall-clock time of a coagulation step among eight stages. The fragmentation fluxes of Equations~(\ref{eq:F_frag}) and (\ref{eq:G_frag}), with their additional integral over the fragment mass $w$, dominate with $62.7\%$. About $28\%$ is spent in the bins crossed by the integration limits $v = x-u$ and $u = x$, where the fluxes are integrated over a fraction of a bin. The other $34\%$ is spent in the bins that lie entirely inside the domain of integration, where the fluxes are assembled from cumulative sums over the fragment distribution. The collision kernel of Equations~(\ref{eq:dv_rms})--(\ref{eq:kernel_phys}) takes a further $18.9\%$. The bulk relative velocity $\Delta v_{\mathrm{bulk}}$ differs from cell to cell, so the kernel must be re-evaluated, and interpolated to the quadrature nodes, in every cell at every call. The coagulation fluxes of Equations~(\ref{eq:F_coag}) and (\ref{eq:G_coag}) and the integral over the collision partner $v$, which is common to all four fluxes, take about $7\%$ each. The relative cost of each stage also depends on the polynomial degree $k$. For example, at $k = 0$, fluxes are evaluated only at bin interfaces, so the integration limit $u = x$ never cuts through a bin and Stage~6 can be omitted. We refer the reader to Paper~I for a comparison of computational costs at different polynomial degrees.

We then ask what limits each stage, the arithmetic throughput of the GPU or its memory system. Figure~\ref{fig:cost}b plots two measurements that separate these cases. The horizontal axis is the FP64 utilization, the rate of double-precision arithmetic sustained by a stage as a fraction of the theoretical peak of the A100 ($9.7$~TFLOPS). The vertical axis is the slowdown of a stage when the tables it reads no longer fit in the $40$~MB L2 cache. These tables, such as the collision kernel at the quadrature nodes and the cumulative fragment sums, are stored for each cell, and we set their total size through the number of cells processed concurrently. The eight stages separate into two groups. Stages 1 and 4--6 are compute-bound: they sustain $40\%$--$90\%$ of the peak FP64 rate and slow down by at most about $25\%$ outside the cache. For comparison, the hydrodynamic solver of \texttt{AthenaK} runs at $8\%$ of the theoretical peak, with individual kernels reaching $22\%$ \citep{Stone2026}. Stages 2, 3, 7, and 8 are memory-bound: they reach less than $20\%$ of the peak rate and take $1.5$ to $2.2$ times longer once their tables exceed the cache.

The cost thus divides along the structure of the scheme: evaluating the collision physics (Equations~\ref{eq:dv_rms}--\ref{eq:kernel_phys}) and resolving the fluxes within the bins crossed by the integration limits are compute-bound, whereas the non-local coupling to the full size distribution in Equations~(\ref{eq:F_coag})--(\ref{eq:G_frag}) is memory-bound. Each group accounts for close to half of the run time. This even split has two practical consequences. First, the coagulation update depends more strongly on double-precision throughput than the hydrodynamics, which is largely bandwidth-limited \citep{Stone2026,Ho2026}. Consumer-grade GPUs execute double-precision arithmetic at $1/64$ of their single-precision rate, which explains why the cost ratio rises from 366 on the A100 to 460 on the RTX~5070~Ti. Second, the compute-bound stages already use the device efficiently, and further speedups have to come from the memory-bound stages, by reducing their memory traffic and keeping their tables within the cache.

\section{Discussion}\label{sec:discussion}
\subsection{The synergy between dust coagulation and the streaming instability}

A central challenge in planetesimal formation via the streaming instability is satisfying strict criteria on the Stokes number and the column metallicity. At standard disk metallicities, the millimeter-sized grains emerging from early dust growth typically have Stokes numbers below the threshold for strong clumping inferred from fixed-size SI simulations. However, inside SI-induced overdensities, the collisional growth timescale can become comparable to the dynamical timescale of the instability itself. Consequently, recent studies have increasingly focused on the coupled co-evolution of dust coagulation and the SI \citep{Ho2024, Carrera2025, Tominaga2025, Vallucci-Goy2026, Pierens2026}.

These studies have explored the interplay between dust growth and aerodynamic clustering across a hierarchy of methodological frameworks and physical perspectives. Using a semi-analytical model, \citet{Carrera2025} demonstrated a robust positive feedback loop: moderate dust concentrations driven by the SI accelerate particle coagulation, and the resulting increase in $\tau_s$ feeds back into the instability to push the system across the strong clumping threshold. Extending this concept to hydrodynamical frameworks coupled with simplified monodisperse or representative-size growth models, \citet{Tominaga2025} and \citet{Pierens2026} investigated the coexistence of coagulation and streaming instabilities, showing that SI-driven density enhancements actively assist dust growth while simultaneously amplifying the instability. From the perspective of overcoming growth barriers, \citet{Vallucci-Goy2026} highlighted that the high local dust-to-gas ratios $\varepsilon$ achieved within SI filaments damp relative turbulent velocities, thereby allowing grains to evade the fragmentation barrier and grow beyond traditional limits. Furthermore, by directly incorporating a multi-species coagulation solver into hydrodynamical SI simulations, \citet{Ho2024} showed that collisional growth converts initially small, non-clumping grains into larger particles capable of driving nonlinear strong clumping.

Our simulation results strongly corroborate this overarching physical picture of a mutually reinforcing synergy, operating as a two-way feedback loop. First, dust coagulation actively promotes the onset of the SI and effectively relaxes the classical conditions required for strong clumping. Consistent with the positive feedback mechanism identified in previous works \citep{Ho2024, Carrera2025, Tominaga2025}, collisional growth continuously shifts the dust size distribution toward larger stopping times, with the fragmentation threshold $v_f$ regulating the maximum attainable grain size. As the mass-weighted Stokes number $\langle\tau_s\rangle$ increases, stronger aerodynamic concentration drives the system into the nonlinear clumping regime, achieving substantially higher local dust-to-gas ratios $\varepsilon$ than non-coagulating counterparts.

Conversely, the development of strong SI clumping feeds back positively into the coagulation process by establishing a growth-favorable environment. Within the dense, high-$\varepsilon$ filaments, heavy mass loading strengthens the aerodynamic backreaction on the gas, which not only damps local turbulent velocities \citep{Vallucci-Goy2026} but also substantially reduces the bulk relative velocities among dust grains. Crucially, during this stage, inter-bin collisional momentum transfer provides an additional effective drag force between dust species, which further suppresses differential drift velocities across the size spectrum. Once $\Delta v$ drops below $v_f$, the local balance between coagulation and fragmentation shifts toward net sticking, enabling assisted grain growth that further accelerates clumping. Together, these processes establish a self-sustaining positive feedback loop that drives rapid planetesimal formation.

\subsection{Caveats and model limitations}\label{subsec:caveats}

While our simulations demonstrate a robust synergy between dust coagulation and the streaming instability, several simplifying assumptions in our current numerical setup warrant discussion and motivate future investigations. Specifically, our present models adopt a constant radial pressure gradient $\Pi$, parameterize sub-grid collision velocities with a fixed turbulence strength $\alpha$ without injecting macroscopic external turbulence, and are restricted to a 2D axisymmetric domain. Relaxing these simplifications will be essential for quantifying how global disk structures, self-consistent turbulent feedback, and 3D non-axisymmetric dynamics regulate the coupled evolution of dust growth and aerodynamic clumping.

First, our simulations adopt a single, constant dimensionless radial pressure gradient $\Pi$. Previous hydrodynamical studies have established that a steeper $\Pi$ drives stronger radial drift and vigorous SI-driven turbulence, which enhances turbulent diffusion and raises the metallicity threshold required for strong clumping \citep{Bai2010b, Sekiya2018, Abod2019, Baronett2024}. Based on our current results, we anticipate that incorporating dust coagulation introduces a twofold dependence on $\Pi$. Beyond enhancing turbulent diffusion, a larger $\Pi$ directly increases the gas headwind and amplifies the bulk differential drift velocities among grains with different stopping times. In regimes where this bulk differential drift dominates over the turbulent relative velocity $\Delta v_{\mathrm{turb}}$ in the collision kernel, a steeper $\Pi$ should substantially lower the local drift-induced fragmentation barrier \citep{Birnstiel2012}. Consequently, we expect a larger $\Pi$ to simultaneously restrict the maximum attainable grain size and elevate the hydrodynamic clumping threshold, fundamentally reshaping the parameter space for planetesimal formation. Exploring a broader range of $\Pi$ values, as well as spatially varying pressure profiles near disk substructures \citep[e.g.,][]{Carrera2021, Carrera2022}, will therefore be essential to quantify how $\Pi$ regulates the final dust clumping efficiency across diverse disk environments.

Second, we employ a fixed turbulence parameter $\alpha$ exclusively within the collisional velocity kernel, without driving external turbulence in the gas hydrodynamics. In realistic protoplanetary disks, macroscopic external turbulence, driven by instabilities such as the magnetorotational instability or vertical shear instability, enhances vertical diffusion, puffs up the dust layer, and suppresses SI filamentation \citep{Gole2020, Lim2024}. When coupled with dust size evolution, the role of turbulence becomes markedly more intricate, as grain growth is governed by the competition between collisional velocities, driven by turbulence and differential drift, and the fragmentation threshold $v_f$. Furthermore, adopting a constant $\alpha$ in the collision kernel neglects the backreaction of dust mass loading on the local turbulent cascade. As shown in previous studies \citep{Xu2022, Vallucci-Goy2026}, heavy mass loading within high-$\varepsilon$ filaments damps local gas velocity fluctuations. Self-consistently coupling the collision kernel to the resolved, mass-loaded turbulent velocity field, alongside incorporating external hydrodynamical turbulence, will be key to capturing this localized damping and its role in facilitating secondary grain growth inside dense clumps.

Finally, our simulations are restricted to a 2D axisymmetric domain. While 2D models capture the core nonlinear physics of the SI at a manageable computational cost, 3D simulations allow non-axisymmetric modes and vertical shearing structures to develop fully. Recent 3D monodisperse SI studies have revealed systematic quantitative differences in the critical metallicity $Z_{\mathrm{crit}}$ required for strong clumping relative to 2D counterparts \citep[e.g.,][]{Li2021, Lim2026}. Specifically, 3D simulations yield a lower $Z_{\mathrm{crit}}$ for larger grains ($\tau_s > 0.02$) but a higher $Z_{\mathrm{crit}}$ for smaller grains ($\tau_s < 0.02$), exhibiting a sharp transition between $\tau_s = 0.02$ and $0.03$ \citep{Lim2026}. Although our GPU-accelerated framework brings fully coupled 3D simulations within reach, a systematic exploration of 3D non-axisymmetric dynamics lies beyond the scope of this study and is deferred to future work. We discuss the feasibility and broader prospects of such 3D models in the following section.

\subsection{Toward 3D simulations with evolving dust and self-consistent disk models}\label{subsec:outlook}


An important implication of this work is that hydrodynamic simulations with a full, evolving dust size distribution are now feasible in three dimensions. This is timely, as dust is increasingly recognized as a key agent in the physics of protoplanetary disks. It provides the opacity that regulates the cooling of the gas and the surface on which volatiles freeze out, and it captures the free charges that couple the gas to the magnetic field. All of these depend on the grain size distribution, which is in turn shaped by the flow, and this nonlinear interaction can be studied only when the dust evolves inside the hydrodynamic simulation.

Most hydrodynamic simulations of disks nevertheless adopt a fixed grain size. In recent years, however, a growing number of studies have allowed the dust to evolve, and they consistently find that the outcome changes. The vertical shear instability is one of the representative cases \citep{Pfeil2026}. In addition, \citet{Yamamuro2026} found that grain growth in massive, gravitationally unstable disks lowers the opacity and leads to more frequent fragmentation and accretion outbursts. Similar sensitivity has been reported for the accretion outbursts at the inner edge of the dead zone \citep{Ziampras2026} and for the location of the water snow line \citep{Vorobyov2026}. The same is true of the magnetic resistivity of young disks \citep{Tsukamoto2023} and of the filtering of dust by gap-opening planets \citep{Drazkowska2019,Pfeil2025}. Most of these studies rely on reduced dust models that follow a maximum grain size or a few representative dust populations. Their computational efficiency makes them particularly attractive for long-term global simulations. Our approach complements these efforts by resolving how the grain size distribution evolves under different physical conditions throughout the disk. Such calculations can also provide useful guidance for developing reduced descriptions of dust evolution.

In co-evolving simulation, the local grain size distribution reflects the competition between collisional evolution and hydrodynamic transport. In dense regions, frequent collisions allow the size distribution to approach a local coagulation--fragmentation equilibrium. As the dust density decreases, the collisional timescale increases approximately as $\rho_d^{-1}$ and can considerably exceed the timescale for advective transport. Under these conditions, the local size distribution becomes increasingly sensitive to the transport history of the grains and can depart substantially from a power law.

\begin{figure*}
  \centering
  \includegraphics[width=\textwidth]{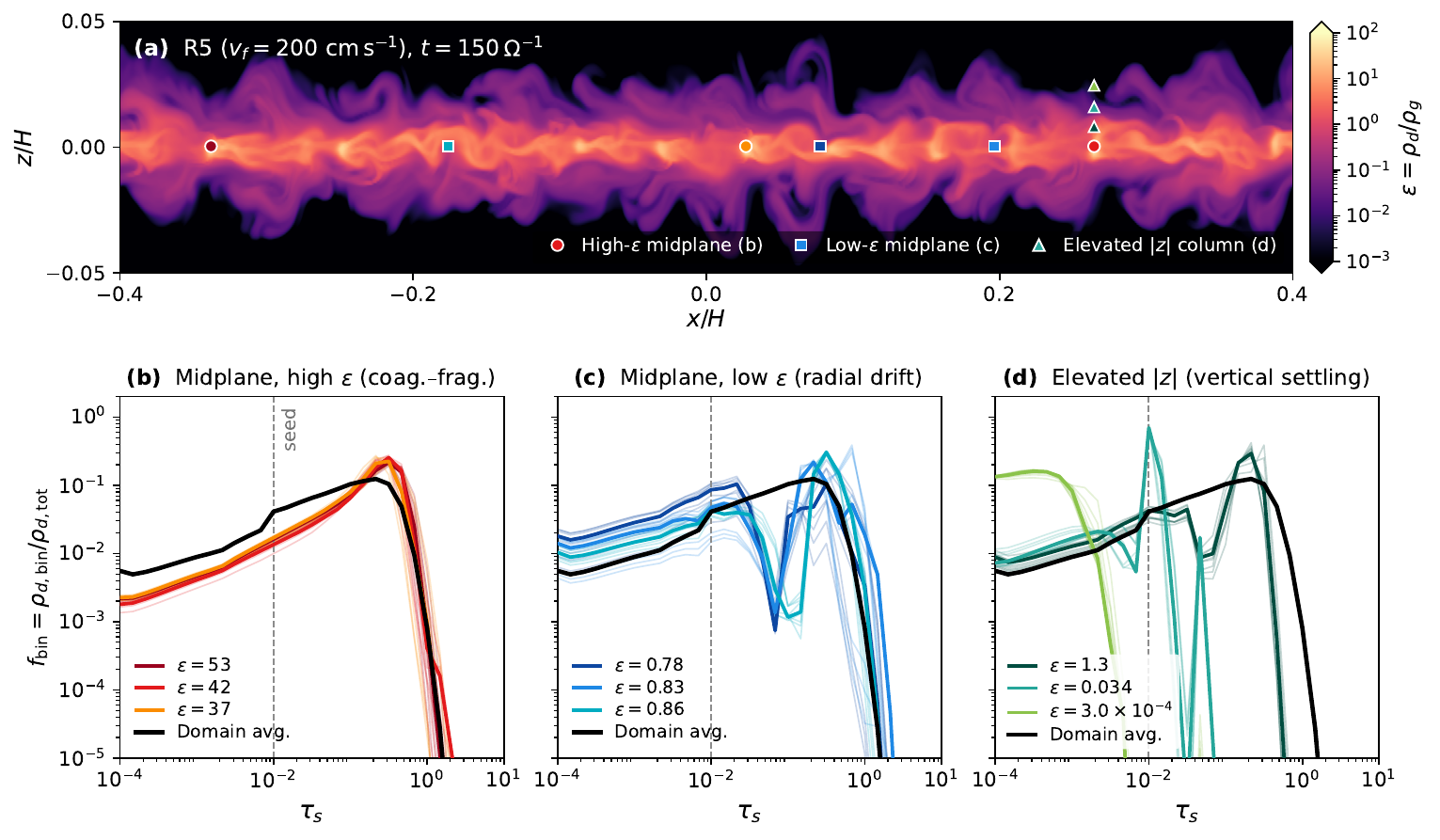}
  \caption{Spatial variation of the local dust size distribution in run R5 at $t = 150\,\Omega^{-1}$.
(a)~Local dust-to-gas ratio $\varepsilon = \rho_d / \rho_g$ in the $x$--$z$ plane ($|z|/H \le 0.05$). Colored symbols mark the grid cells sampled below: high-$\varepsilon$ midplane filaments (circles), low-$\varepsilon$ midplane voids (squares), and an elevated vertical column (triangles). (b)--(d)~Local normalized size distributions, $f_{\mathrm{bin}} = \rho_{d,\mathrm{bin}}/\rho_{d,\mathrm{tot}}$, for the marked cells (thick colored curves) and their eight $3\times 3$ neighbors (thin matching curves). The thick black curve shows the mass-weighted domain average $\langle \rho_{d,\mathrm{bin}}\rangle / \langle \rho_{d,\mathrm{tot}}\rangle$ (matching Figure~\ref{fig:distribution}(a)), and the vertical dashed line marks the seed size $\tau_s = 10^{-2}$. While the domain average resembles a smooth power law, individual cells show distinct regimes: (b)~high-$\varepsilon$ midplane cells follow a coagulation--fragmentation power law up to the fragmentation barrier; (c)~midplane cells between filaments show two peaks separated by a pronounced minimum at $\tau_s \simeq 0.07$--$0.1$; and (d)~elevated cells ($z/H = 0.008$, $0.016$, and $0.025$) are truncated at progressively smaller $\tau_s$ with height by vertical settling.}
  \label{fig:local_dist}
\end{figure*}

Figure~\ref{fig:local_dist} illustrates this competition in run R5 at $t = 150\,\Omega^{-1}$. Inside the dense midplane filaments (panel~b), the grain size distribution closely follows a power law up to the fragmentation barrier. These filaments contain most of the dust mass and thus largely determine the shape of the domain-averaged distribution in Figure~\ref{fig:distribution}(a). In the midplane between filaments ($\varepsilon \simeq 0.8$, panel~c), the distribution shows a peak at $\tau_s \simeq 0.2$--$0.3$, close to that seen inside the filaments. A pronounced minimum at $\tau_s \simeq 0.07$--$0.1$ separates this peak from an enhanced population of small grains. We suggest that large grains formed in the filaments drift into the surrounding regions faster than local collisions can replenish grains of intermediate size. Above the midplane (panel~d), vertical settling progressively removes larger grains, shifting the upper cutoff of the size distribution toward smaller $\tau_s$ with increasing height. Understanding how these spatial variations arise can help inform the choice of representative grain populations and the underlying size distributions in reduced models, particularly for applications sensitive to the local dust opacity, grain surface area, and charge balance.

Three-dimensional dust evolving simulations become possible because of the low cost of the coupled scheme, and GPU acceleration (Section~\ref{subsec:performance}). Each of our two-dimensional runs required of order 100 GPU hours, so the corresponding three-dimensional simulation is feasible at of order 1000 GPU node hours, well within a typical allocation at national computing facilities. The most immediate applications are three-dimensional simulations of the SI and of the vertical shear instability with evolving dust. For the SI, this allows us to test whether the synergy between growth and clumping persists once the non-axisymmetric dynamics discussed in Section~\ref{subsec:caveats} is included. For the vertical shear instability, three dimensions add vortices that trap dust and can lead to strong clumping \citep{Huang2025}. We expect grain growth to be assisted in these dense regions in the same way as in the SI filaments, while it also weakens the instability itself. Following both effects together requires an evolving size distribution in three dimensions, which is now within reach.

In the longer term, the scheme is a step toward self-consistent models of protoplanetary disks. The size distribution in local grid cell directly provides the dust opacity and the grain surface area. The scheme can therefore be coupled to the cooling of the gas and to a reduced chemical network without assuming a grain size. The thermal structure and the chemistry then evolve together with the dust. This is promising for problems such as the depletion of CO observed in many disks. The depletion is thought to require the growth and settling of ice-coated grains \citep{Krijt2020,VanClepper2022}, but it has so far been modeled with prescribed gas dynamics. The same approach also allows us to produce more realistic synthetic observations. Rings and gaps observed with ALMA are commonly interpreted using simulations with fixed grain sizes, with a size distribution assumed in post-processing \citep{Zhang2018}. With evolving dust, the continuum emission at different wavelengths can be computed from the grains that the simulation itself produces. This is particularly important in dense structures such as SI filaments, which are optically thick at millimeter wavelengths \citep{Scardoni2021} and, as shown in Section~\ref{subsec:results}, contain much larger grains than their surroundings.

\section{Conclusion}\label{sec:conclusion}

In this work, we extended the high-order discontinuous Galerkin dust coagulation solver \texttt{GRACE-DG} to conserve both mass and momentum across sticking, cratering, mass transfer, and fragmentation, and coupled it to the GPU-accelerated multifluid hydrodynamics code \texttt{Aether.jl}. We verified the extended solver against newly derived analytic velocity solutions and applied the coupled framework to two-dimensional stratified SI simulations initialized with small, non-clumping grains ($\tau_{s,0} = 0.01$ at $Z = 0.02$, $\Pi = 0.05$, and $\alpha = 10^{-5}$). Our main findings are summarized as follows:

\begin{enumerate}
    \item Conservative momentum transfer and benchmark accuracy: Formulating the momentum flux in grain-mass space alongside the mass flux guarantees exact conservation of total dust mass and momentum to machine precision within every grid cell. Across constant-kernel coagulation, additive-kernel coagulation, and multiplicative-kernel fragmentation benchmarks spanning seven orders of magnitude in mass ($N = 40$, $k = 2$), the mass-weighted relative error in dust velocity remains below $0.1\%$ (Table~\ref{tab:velocity_error}).

    \item Fragmentation threshold and two-way SI--coagulation feedback: Starting from non-clumping grains, triggering strong clumping depends critically on whether the fragmentation velocity $v_f$ allows growth into the SI-active regime ($\langle\tau_s\rangle \gtrsim 0.1$). Sub-critical runs ($v_f \le 150\,\mathrm{cm\,s^{-1}}$) stall below $\langle\tau_s\rangle \approx 0.07$ and remain weakly concentrated, whereas raising the threshold to $v_f = 200\,\mathrm{cm\,s^{-1}}$ initiates strong clumping past the Roche density ($\rho_{\rm Roche} \approx 177\,\rho_{g,0}$). Inside dense filaments, aerodynamic backreaction damps bulk differential drift below $v_f$, triggering secondary growth past $\tau_s \sim 1$ via sticking and mass transfer (Figures~\ref{fig:time_evol} and \ref{fig:distribution}).

    \item Dynamical importance of collisional momentum transfer: Conserving momentum during collisions acts as an effective mutual drag across the grain-size distribution. At the upper tail of the size spectrum, where fast-drifting upstream grains penetrate narrow filaments, momentum transfer keeps newly formed large grains at slow, mass-weighted velocities. This already reduces $\Delta v_{\rm bulk}$ below $v_f$ at moderate dust-to-gas ratios ($\varepsilon \sim 10\text{--}30$) and keeps it $3\text{--}6\times$ lower than in the mass-only run across $\varepsilon \sim 50\text{--}400$, advancing Roche-density crossing by $\sim 50\,\Omega^{-1}$ and more than doubling peak dust densities ($\max(\rho_d/\rho_{g,0}) \approx 1600$ vs.\ $\approx 700$; Figures~\ref{fig:morphology}--\ref{fig:distribution}).

    \item Computational efficiency and outlook: Using GPU acceleration and operator splitting ($\Delta t_{\rm coag} = 0.1\,\Omega^{-1}$), each coupled two-dimensional SI run with $N = 31$ dust fluids requires only of order $100$ GPU hours ($\sim 120$ GPU hours on a single RTX~5070~Ti). Profiling on an NVIDIA A100 shows an even split between compute-bound and memory-bound stages (Figure~\ref{fig:cost}), placing fully coupled three-dimensional simulations of the SI, vertical shear instability, and self-consistent disk models within practical reach.
\end{enumerate}

Overall, our results underscore that dust collisional evolution and the streaming instability cannot be treated in isolation. Rather than acting as a single static parameter, the dust size or Stokes number evolves self-consistently as a coupled outcome of the surrounding gas and dust hydrodynamical conditions. Future extensions incorporating 3D non-axisymmetric domains and self-consistent turbulence strength will further quantify the efficiency of planetesimal formation across diverse protoplanetary disk environments.

\section*{Acknowledgments}
This work is supported by the National Natural Science Foundation of China (NSFC) under Grant Nos. 12233004, 12325304, 12342501, and by the Tsinghua University Dushi Program. J.Y. thanks Pinghui Huang for valuable discussions. KWH acknowledge the support by grant NSF PHY-2309135 and Simons Foundation International SFI-MPS-T-Institutes-00021142, LB. KWH has also benefited from the Mitchel Postdoctoral Scholar Career Development Fund. The authors acknowledge the use of generative AI tools during the research and writing process: Zhipu GLM 5.3 was used for assistance with code development, and Google Gemini Argon 4.0 and Neon 4.0 were used to assist in drafting portions of the manuscript. The Center of High performance computing at Tsinghua University provided part of the computational resources.


\appendix
\section{Analytic Solutions for Grain Velocity}\label{sec:velocity_solution}

This appendix details the mathematical derivations of the exact analytic dust velocities for all three benchmark tests. Given a known mass distribution $f(x,\tau)$, the governing momentum equations become strictly linear. By treating the momentum density $p(x,\tau) = x f(x,\tau) v_d(x,\tau)$ as a passive scalar during the collisional, we obtain closed-form solutions utilizing Laplace transforms for the coagulation benchmarks and direct integration for the fragmentation benchmark.

\subsection{Coagulation with the constant kernel}
To derive the analytic velocity profiles for the pure coagulation tests, we first establish the governing momentum equation. Starting from the general formulation in Equation \ref{eq:pfrag}, we can recover the standard continuous coagulation momentum equation by setting $b(x, y-z, z) = \delta(x-y)$, $a(x; y-z, z) = (y-z)/y$, and $a(x; z, y-z) = z/y$, and replacing the fragmentation kernel $\mathcal{K}_{\mathrm{frag}}$ with the coagulation kernel $\mathcal{K}_{\mathrm{coag}}$:
\begin{equation}\label{eq:app_pcoag}
    \frac{\partial p(x,\tau)}{\partial \tau} = \int_0^{x}\mathcal{K}_{\mathrm{coag}}(x-y,y) p(x-y,\tau)f(y,\tau)\,\mathrm{d}y - p(x,\tau)\int_0^{\infty}\mathcal{K}_{\mathrm{coag}}(x,y)f(y,\tau)\,\mathrm{d}y.
\end{equation}
Under a constant coagulation kernel $\mathcal{K}_{\mathrm{coag}}(x,y) = 1$, the loss term in the momentum conservation equation depends exclusively on the total number density $N(\tau) = \int_0^\infty f(x,\tau)\,\mathrm{d}x$. The evolution of the momentum density therefore reduces to,
\begin{equation}
    \frac{\partial p(x,\tau)}{\partial \tau} = \int_0^x p(x-y,\tau)f(y,\tau)\,\mathrm{d}y - N(\tau)p(x,\tau).
\end{equation}

Let $P(s,\tau)$ and $F(s,\tau)$ denote the Laplace transforms of $p(x,\tau)$ and $f(x,\tau)$ with respect to mass $x$. By applying this transform, the convolution integral becomes an algebraic product, reducing the system to a first-order ordinary differential equation (ODE) in time:
\begin{equation}\label{eq:app_const_laplace}
    \frac{\partial P(s,\tau)}{\partial \tau} = [F(s,\tau) - N(\tau)] P(s,\tau).
\end{equation}
Taking the Laplace transform of $f(x,\tau) = \frac{4}{T^2} \exp\left(-\frac{2x}{T}\right)$, where $T \equiv 2+\tau$, yields $F(s,\tau) = 4/[T(sT+2)]$ and a total number density $N(\tau) = 2/T$. Thus, the coefficient in the momentum equation simplifies to $F(s,\tau) - N(\tau) = -2s/(sT+2)$. Separating variables and integrating Equation~\ref{eq:app_const_laplace} from $t=0$ to $t=\tau$ yields the general solution for the transformed momentum density:
\begin{equation}\label{eq:app_const_P}
    P(s,\tau) = P(s,0) \left[ \frac{2(s+1)}{sT+2} \right]^2.
\end{equation}

To obtain the physical momentum distribution, we evaluate $P(s,0)$ for our specific initial conditions and apply an inverse Laplace transform. For the primary case ($v_d(x,0) = x$), the initial momentum density $p(x,0) = x^2 \exp(-x)$ transforms to $P(s,0) = 2/(s+1)^3$. Substituting this into Equation~\ref{eq:app_const_P} and expanding via partial fractions yields a direct algebraic inversion, recovering the exact $p(x,\tau)$ profile presented in Equation~\ref{eq:p_cc_x}. Following the identical procedure for the stress test ($v_d(x,0) = 1/x$), substituting the initial state $P(s,0) = 1/(s+1)$ into Equation~\ref{eq:app_const_P} and inverting directly provides the corresponding momentum density provided in the main text in Equation \ref{eq:p_cc_ox}.

\subsection{Coagulation with the additive kernel}
For the additive kernel $\mathcal{K}_{\mathrm{coag}}(x,y) = x+y$, the momentum evolution given by Equation~\ref{eq:app_pcoag} reduces to,
\begin{equation}
    \frac{\partial p(x,\tau)}{\partial \tau} = x \int_0^x p(x-y,\tau)f(y,\tau)\,\mathrm{d}y - p(x,\tau)[x N(\tau) + 1].
\end{equation}
Taking the Laplace transform, the factor $x$ becomes $-\partial/\partial s$, and we have,
\begin{equation}\label{eq:A6}
    \frac{\partial P(s,\tau)}{\partial \tau} + \Phi(s,\tau) \frac{\partial P(s,\tau)}{\partial s} = -\left(1 + \frac{\partial \Phi(s,\tau)}{\partial s}\right)P(s,\tau),
\end{equation}
where $\Phi(s,\tau) \equiv F(s,\tau) - N(\tau)$ itself satisfies $\partial_\tau \Phi + \Phi \partial_s \Phi = -\Phi$, as obtained by taking the Laplace transform of Equation \ref{eq:fcoag}. We solve this equation using the method of characteristics. By defining a characteristic curve parameterized by time, we set its trajectory to satisfy $\mathrm{d}s/\mathrm{d}\tau = \Phi(s,\tau)$. Along the characteristic starting at $s_0$, $\Phi = \Phi_0(s_0)e^{-\tau}$ with $\Phi_0(s_0) = 1/(s_0+1) - 1$, so that
\begin{equation}\label{eq:A7}
    s = s_0 + T \Phi_0(s_0) = \frac{(\sigma-1)(\sigma-T)}{\sigma}, \quad \sigma \equiv s_0 + 1,
\end{equation}
where $T \equiv 1 - e^{-\tau}$. The Jacobian $J \equiv \partial s/\partial s_0 = 1 - T/\sigma^2$ satisfies $\mathrm{d}\ln J/\mathrm{d}\tau = \partial_s \Phi$. Equation~\ref{eq:A6} thus simplifies to $\mathrm{d}\ln(PJ)/\mathrm{d}\tau = -1$. Integrating this relation with the initial condition $J_0 = 1$ yields $PJ = P_0 e^{-\tau}$, thus, 
\begin{equation}\label{eq:app_add_general}
    P(s,\tau) = P(s_0,0) \frac{(1-T)\sigma^2}{\sigma^2 - T}.
\end{equation}
Solving Equation \ref{eq:A7} for $\sigma$, we find $\sigma^2 - T = \sigma D$ with $D \equiv \sqrt{(s+1+T)^2 - 4T}$ and $1/\sigma = [(s+1+T) - D]/(2T)$. 

To obtain the physical momentum distribution, we evaluate $P(s_0,0)$ for our specific initial conditions and apply an inverse Laplace transform. For the primary case ($v_d(x,0) = x$), the initial momentum density $p(x,0) = x^2 \exp(-x)$ yields the transform $P(s_0,0) = 2/\sigma^3$. Substituting this into Equation~\ref{eq:app_add_general} gives the transformed solution $P(s,\tau) = \frac{2(1-T)}{\sigma^2 D}$. Performing the inverse Laplace transform, which naturally involves modified Bessel functions of the first kind, $I_0$ and $I_1$, yields the exact analytic profile presented in Equation~\ref{eq:p_ca_x}. Similarly, substituting the stress-test initial state $P(s_0,0) = 1/\sigma$ (corresponding to $v_d(x,0) = 1/x$) into Equation~\ref{eq:app_add_general} gives $P(s,\tau) = \frac{1-T}{D}$. Applying the inverse transform then yields the corresponding analytic momentum density provided in Equation~\ref{eq:p_ca_ox}.

\subsection{Linear fragmentation with the multiplicative kernel}
Under the linear fragmentation model, a target grain of mass $y$ breaks upon collision with a projectile grain of mass $z$, which itself remains intact. Consequently, the general fragmentation evolution from Equation~\ref{eq:ffrag} takes the form
\begin{equation}\label{eq:app_ffrag_linear}
    \frac{\partial f(x,\tau)}{\partial \tau} = \int_0^\infty \mathrm{d}z \int_x^\infty \mathrm{d}y\, \mathcal{K}_{\mathrm{frag}}(y,z) \tilde{b}(x,y;z) f(y,\tau) f(z,\tau) - f(x,\tau) \int_0^\infty \mathcal{K}_{\mathrm{frag}}(x,y) f(y,\tau)\,\mathrm{d}y.
\end{equation}
For this benchmark, we consider a multiplicative fragmentation kernel $\mathcal{K}_{\mathrm{frag}}(y,z) = yz$ and a uniform binary breakage distribution $\tilde{b}(x,y;z) = 2/y$ (see Equation~\ref{eq:binary_breakage}). To simplify the system, it is convenient to introduce the variable $q(x,\tau) \equiv f(x,\tau)v_d(x,\tau) = p(x,\tau)/x$. Applying the specific kernel and breakage functions, the momentum equation reduces to,
\begin{equation}\label{eq:app_frag_q}
    \frac{\partial q(x,\tau)}{\partial \tau} = 2 \int_x^\infty q(y,\tau)\,\mathrm{d}y - x q(x,\tau).
\end{equation}
Remarkably, Equation \ref{eq:app_frag_q} is structurally identical to the equation of $f(x,\tau)$. Thus, it admits the general integral solution,
\begin{equation}\label{eq:app_frag_general}
    q(x,\tau) = e^{-x\tau} \left[ q(x,0) + \int_x^\infty \left(2\tau + \tau^2(y-x)\right) q(y,0)\,\mathrm{d}y \right],
\end{equation}
which holds for any initial velocity condition.

For the primary test case ($v_d(x,0) = x$), the initial state is $q(x,0) = x \exp(-x)$. Evaluating the integrals directly yields
\begin{equation}
    q(x,\tau) = (1+\tau)e^{-x(1+\tau)} \left[ x(1+\tau) + 2\tau \right].
\end{equation}
Dividing this expression by the analytic number density $f(x,\tau) = (1+\tau)^2 \exp(-x(1+\tau))$ recovers the exact dust velocity presented in Equation~\ref{eq:vx}. Conversely, for the stress test ($v_d(x,0) = 1/x$), the initial condition is $q(x,0) = \exp(-x)/x$. The relevant integrals in Equation~\ref{eq:app_frag_general} evaluate to $\int_x^\infty y^{-1}e^{-y}\,\mathrm{d}y = E_1(x)$ and $\int_x^\infty y^{-1}(y-x)e^{-y}\,\mathrm{d}y = e^{-x} - x E_1(x)$, where $E_1(x) \equiv \int_x^\infty t^{-1}e^{-t}\,\mathrm{d}t$ denotes the exponential integral. By introducing the scaled exponential integral $R(x) \equiv e^x E_1(x)$, Equation~\ref{eq:app_frag_general} reduces to,
\begin{equation}
    q(x,\tau) = e^{-x(1+\tau)}\left[\frac{1}{x} + 2\tau R(x) + \tau^2\bigl(1-xR(x)\bigr)\right].
\end{equation}
Multiplying this result by $x$ furnishes the exact momentum density $p(x,\tau)$. Subsequent division by $xf(x,\tau)$ yields the closed-form dust velocity detailed in Equation~\ref{eq:vox}.


\bibliography{coag}{}
\bibliographystyle{aasjournalv7}



\end{CJK*}
\end{document}